# Data Centers in Space: A Thermal and Energy Assessment of Orbital Computing

Tengfei Luo[1,2,*], Yang Liu[1], and Seunghyun Moon[1]

[1]Department of Aerospace and Mechanical Engineering, University of Notre Dame, Notre Dame, IN 46556, USA

[2]Lead contact

[*]Correspondence: tluo@nd.edu

**Summary**

Proposals to move data centers into orbit rest mainly on two claims: space is a cold heat sink and solar energy is abundant and free. We investigate both aspects for data centers in standard low Earth orbit (LEO), dawn–dusk sun-synchronous orbit (SSO), and geostationary orbit. For a reference 10 MW IT load, about 9,100 $m^2$ of radiator is needed, more than 20 times the radiator area of the International Space Station. When continuous operation is required, the batteries for eclipse take much of the launch mass: 32.5% in standard LEO and 14.5% in dawn–dusk SSO. For dawn–dusk SSO and an expected five-year life, launch alone costs three to four times the annual budget of a comparable terrestrial facility at $1,400/kg, and 44–59% of it at a projected $200/kg. Orbital data centers are thermally feasible in principle, but their practicality depends on chip-to-radiator cooling technologies, and the economics on lighter components.

## 1. Introduction

The global demand for artificial intelligence (AI) computation is outpacing the expansion of infrastructure. In 2024, data centers consumed ~415 TWh of electricity worldwide (~1.5% of global demand), and the International Energy Agency (IEA) projects this figure to reach 945 TWh by 2030 [1]. Cooling accounts for a substantial share of this electricity. The IEA puts it at ~7% in efficient hyperscale facilities and ~30% in less efficient enterprise facilities [1]. The global average power usage effectiveness (PUE), defined as the ratio of total facility power to IT power, has stalled near 1.56 despite two decades of optimization [2]. Moreover, evaporative cooling, the industry workhorse, consumes water at an average of ~1.9 L/kWh of IT energy [3]. U.S. data centers directly consumed an estimated 66 billion liters (17 billion gallons) of water in 2023 [4], with roughly ten times that volume embodied in the electricity they use [3]. These factors have prompted community opposition to proposed facilities [3], and a growing number of U.S. municipalities have imposed moratoriums on new data center construction, citing water and grid impacts among their reasons [5]. Meanwhile, grid interconnection has become a bottleneck. For generation and storage projects in U.S. interconnection queues, the median time from request to commercial operation reached five years for projects completed in 2023 [6], and data centers now compete for the same transmission capacity.

What if we moved compute off-planet? One motivation is that low Earth orbit (LEO) offers a solar irradiance (~1,361 $W/m^2$) that is ~40% higher than at the best terrestrial sites [7]. More importantly, space provides a cold radiative heat sink, which replaces chillers and cooling towers with passive thermal radiation. Google’s Project Suncatcher proposed an illustrative 81-satellite cluster of Trillium tensor processing units (TPUs) in a 650 km dawn–dusk sun-synchronous orbit (SSO), with a two-satellite prototype mission planned for early 2027 [8]. Starcloud (formerly Lumen Orbit) launched Starcloud-1 in 2025, carrying the first NVIDIA H100 graphics processing unit flown in space, and subsequently reported training a small language model in orbit [9]. In 2026, SpaceX filed Federal Communications Commission applications for a constellation of up to one million satellites [10], and Blue Origin announced TeraWave, a 5,408-satellite optical network backbone, followed by Project Sunrise, a proposed constellation of up to 51,600 orbital data center satellites [11]. The European Commission’s Horizon Europe ASCEND study led by Thales Alenia Space has examined the feasibility of orbital data centers from a carbon-neutrality perspective [12]. These proposals share one architecture, which is a constellation of small satellites instead of a single large platform. The Suncatcher study describes a cluster of ~1 km radius with 100–200 m between neighboring spacecraft, linked by free-space optical interconnects [8], and the SpaceX and Blue Origin filings also describe constellations of many spacecraft [10, 11]. What enables these proposals is the reduction in launch cost, from ~$54,500/kg in the Space Shuttle era to ~$1,400/kg for Falcon Heavy to LEO, a ~40-fold decrease [13, 14]. A further reduction to ~$200/kg is projected for Starship-class vehicles [15].

The literature on orbital data centers has analytical gaps. Aili et al. [16] proposed carbon-neutral orbital data centers with a simplified radiator model for a surface facing away from Earth. This model omits the Earth-facing side, where Earth’s infrared emission (~240 $W/m^2$) and albedo (~0.30 of the solar flux) impose substantial heat loads [17], and it does not resolve the chip-to-radiator heat path. Shi et al. [18] reviewed thermal management technologies for space data centers, including heat pipes, pumped fluid loops, and advanced radiator concepts, but did not perform system-level calculations or compare orbital and terrestrial architectures quantitatively. Starcloud’s white paper [19] presents a concept design, but its radiator sizing uses a view factor of 0.25 to Earth and applies the solar absorptivity (0.09) to Earth’s infrared emission. Together, these underestimate the load from Earth as ~15 $W/m^2$ (Section 3.2). McCalip [20] offered a techno-economic comparison but focused on cost modeling instead of thermal analysis.

Computer-architecture studies have surveyed the design space [21] and built cost and network models, both for space micro-data centers that process Earth-observation data in orbit [22, 23] and for orbital AI training clusters [24]. They concluded that orbital compute is costlier than the terrestrial counterpart. However, their radiator sizing is simplified. One study assumes a fixed-temperature radiator that sees only deep space, with no heat load from the Sun or Earth [23], and another [24] assumes a constant 20 °C radiator and adopts the net rejection flux of 633 $W/m^2$ from Ref. [19].

In this study, we perform a semi-quantitative thermal and energy analysis of data centers in space and compare them with a terrestrial facility for three orbits: standard LEO, dawn–dusk SSO, and geostationary orbit (GEO). We identify the dominant mass and cost drivers and evaluate the temperature drop from the chip to the radiator panel. We then determine the launch price, radiator specific mass, energy storage policy, and operating temperature at which the launch cost of an orbital data center, spread over the operating life of its hardware, stays within the annual budget of its terrestrial counterpart. We do not consider data latency, bandwidth, or ground station requirements, which constrain the computing workloads that are viable in orbit. Our goal is not to advocate or dismiss space data centers, but to provide an objective engineering assessment of a concept that is attracting large investment.

## 2. The Benefits of Space

Terrestrial data centers face three resource challenges: energy for cooling, grid access, and water for evaporative heat rejection. All three are largely mitigated in orbit. This section examines the corresponding advantages of space data centers for a reference facility with a 10 MW IT load.

### 2.1 Radiative Heat Rejection to Space

On Earth, data centers reject waste heat through chillers and cooling towers that transfer the heat to an ambient at ~300 K. We assume a chiller coefficient of performance (COP) of 5, representative of large water-cooled centrifugal machines, and a facility PUE of 1.3. This is a conventional chilled-water scenario that lies between the ~1.56 industry average [2] and the ~1.1 reported for the most efficient hyperscale data centers [25]. For a 10 MW IT load, this leads to $(1.3 - 1) \times 10$ MW $\approx 3$ MW of electrical overhead, of which the chillers consume ~2 MW (10 MW ÷ COP 5) and pumps, fans, cooling towers, and power-distribution losses account for the remaining 1 MW. Figure 1 contrasts the terrestrial cooling chain with its orbital counterpart, where the chillers and cooling towers give way to a pumped loop and radiator panels.

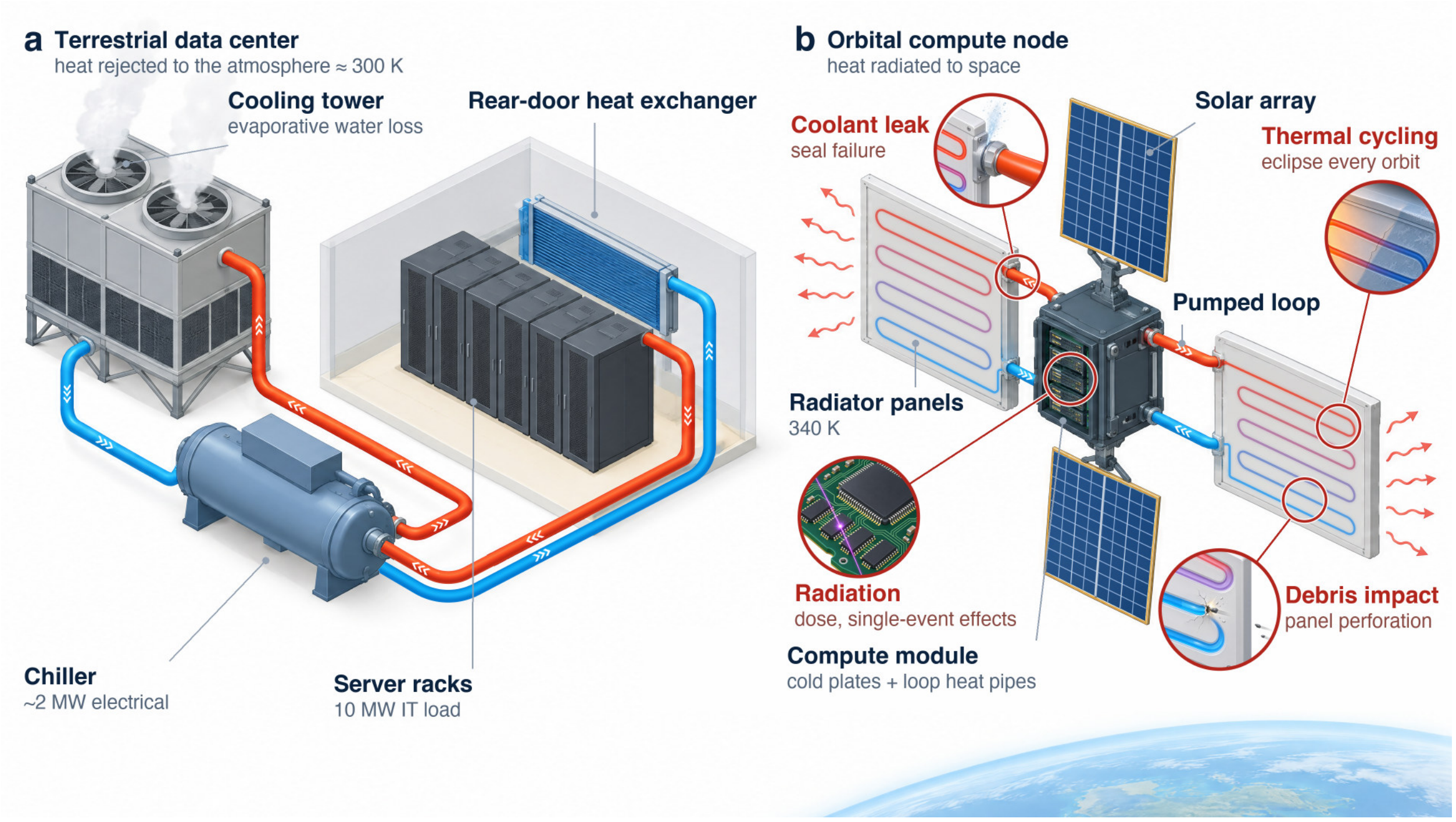

***Figure 1.*** *Schematic comparison of the heat-rejection paths of (a) a terrestrial chilled-water data center, in which heat from the server racks passes through rear-door or cold-plate heat exchangers and a chilled-water loop to mechanical chillers and evaporative cooling towers that reject it to the ~300 K ambient, and (b) an orbital compute node, in which cold plates and loop heat pipes carry the heat to a pumped loop and deployable radiator panels that emit it to space. Red circles in (b) mark the parts affected by the reliability risks discussed in Section 3.3, and the insets show the failure modes: thermal cycling, coolant leaks, radiation, and debris impact.* The *deep-space-facing side of the radiator sees ~3 K,* while *the* Earth*-facing side* sees *an effective sink of ~252 K in LEO. For the 10 MW IT load, the terrestrial PUE of 1.3 implies 3 MW of overhead, of which ~2 MW is chiller input. In orbit the overhead is ~0.2 MW, mostly pumping (Section 4.1).*

In LEO, the situation is different. Figure 2a illustrates the energy transfer paths of a radiator. The radiative sink of deep space is at ~3 K, and heat is rejected passively according to the Stefan–Boltzmann law:

$$q = \varepsilon\sigma T^4 \tag{1}$$

where $\varepsilon$ is the surface emissivity and $\sigma = 5.67 \times 10^{-8}$ W m$^{-2}$ K$^{-4}$ is the Stefan–Boltzmann constant. A practical space radiator also absorbs heat from its environment, which includes Earth’s infrared emission (~240 W/m$^2$) and reflected sunlight (albedo ~0.3) on the nadir-facing side. For a double-sided panel with one face toward nadir and the other toward zenith, and with no direct solar illumination of either face, the net rejection per unit planform area is

$$q_{\mathrm{net}} = 2\varepsilon\sigma T^4 - F(\varepsilon q_{\mathrm{IR}} + \alpha_{\mathrm{s}} a S k) \tag{2}$$

where $F = [R_{\mathrm{E}}/(R_{\mathrm{E}} + h)]^2$ is the view factor from the panel to Earth (0.89 at 400 km), $q_{\mathrm{IR}} \approx 240$ W/m$^2$ is Earth’s infrared emission, $a \approx 0.30$ is its albedo, $S = 1{,}361$ W/m$^2$ is the solar constant, $\alpha_{\mathrm{s}}$ is the solar absorptivity of the radiator coating, and $k$ is an orbit-average weighting of the albedo load (0.35 in standard LEO, 0.20 in dawn–dusk SSO, Section 3.2). With $\varepsilon = 0.9$, $\alpha_{\mathrm{s}} = 0.12$, and $T = 340$ K (67 °C), Eq. (2) gives $1{,}364 - 206 \approx 1{,}158$ W/m$^2$ of planform area in LEO [17]. All radiator areas and masses in this study, at any radiator temperature, are calculated from Eq. (2) with these parameter values (Methods).

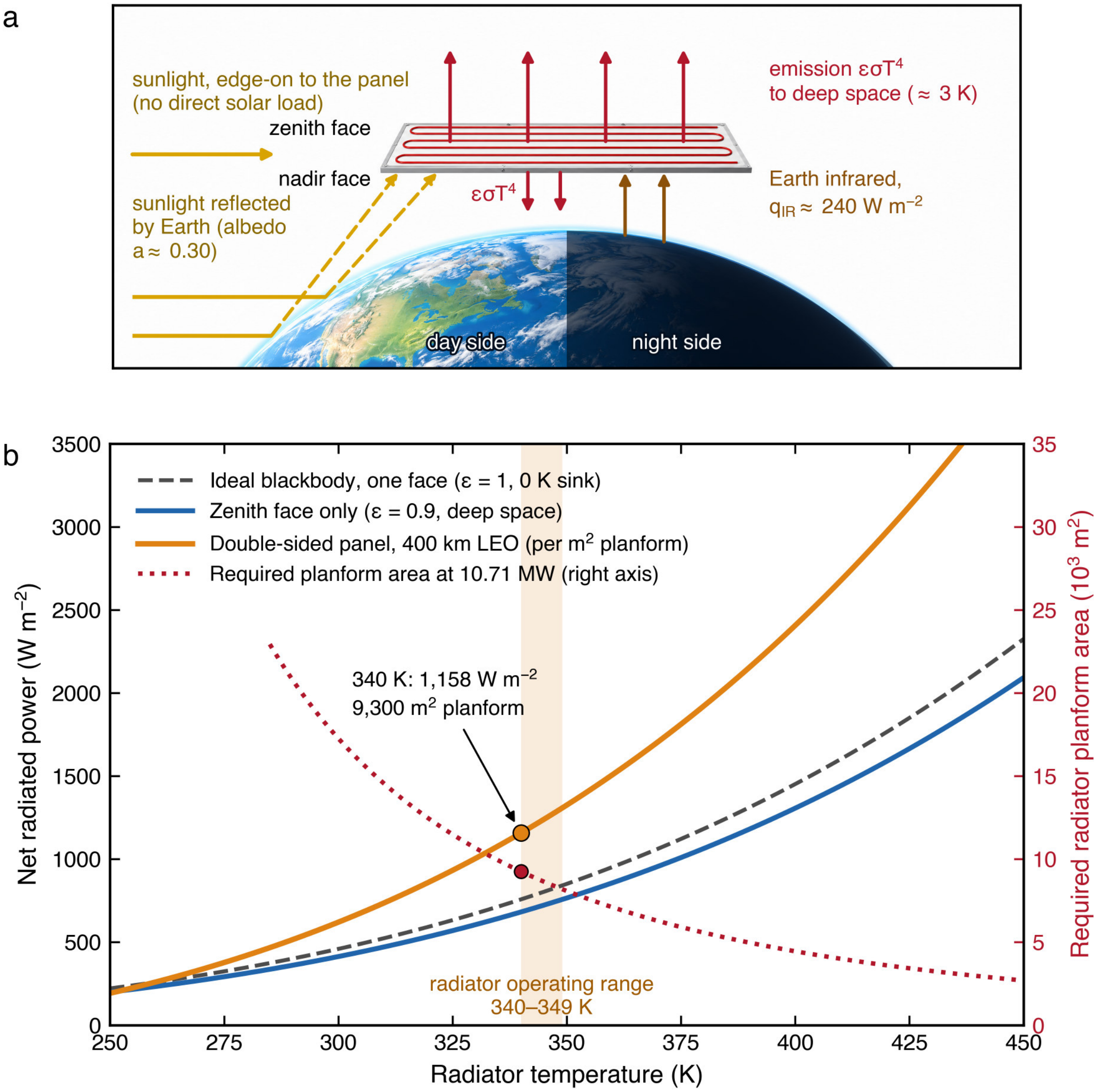

***Figure 2.*** *Radiative heat rejection in LEO. (a) Heat balance of a double-sided radiator panel at 400 km (not to scale). The zenith face radiates to deep space (~3 K). The nadir face radiates toward Earth and absorbs Earth's infrared emission (~240 W/$m^2$) and sunlight reflected by the day side of Earth (albedo ~0.30). The panel is edge-on to the Sun, so it receives no direct sunlight. The view factor from the panel to Earth is 0.89, and the albedo load is averaged over the orbit (weight $k = 0.35$ in LEO). (b) Net radiated power (left axis) vs. radiator temperature for an ideal blackbody, a zenith-facing surface ($\varepsilon = 0.9$), and the double-sided panel in (a) ($\varepsilon = 0.9$, $\alpha_s = 0.12$). The blackbody and zenith-facing curves are per $m^2$ of emitting surface; the double-sided curve is per $m^2$ of planform (two emitting faces). The dotted curve (right axis) is the planform area required at the 10.71 MW sizing load. The circles mark the 340 K baseline (1,158 W/$m^2$, ~9,300 $m^2$). The shaded 340–349 K band is the radiator operating range consistent with the 358 K junction limit and the transport drops of Section 3.1.*

Figure 2b shows how the radiated power depends on the radiator temperature. Three observations follow. First, the heat loads from Earth on the nadir face are not negligible. At 340 K, they reduce the net rejection from the 1,364 W/$m^2$ that a deep-space estimate would give to 1,158 W/$m^2$, a 15% penalty. The penalty grows at lower temperature (25% at 300 K) because emission falls as $T^4$ while the absorbed loads do not. Second, the $T^4$ dependence rewards a higher radiator temperature. The planform area (right axis) required at the 10.71 MW sizing load falls from ~17,300 $m^2$ at 300 K to ~9,300 $m^2$ at 340 K and ~5,600 $m^2$ at 380 K, which is why the transport temperature budget of Section 3.1 and the higher-temperature hardware of Section 4.4 matter. The 10.71 MW sizing load is the 10.2 MW of waste heat (the 10 MW IT load plus the 0.2 MW of pumping and control overhead, Section 4.1) with a 5% thermal allowance. Third, at the 340 K baseline, the ~9,300 $m^2$ of planform area (the one-sided footprint of double-sided panels) is large but not out of reach. For comparison, the solar arrays of the International Space Station (ISS) span ~2,500 $m^2$ [7].

Space data centers can thus have a near-unity PUE. Passive radiative cooling removes ~2.8 MW of overhead (3.0 MW on Earth vs. ~0.2 MW in orbit for pumps and controls, Section 4.1). In orbit this matters more than on the ground, because every watt consumed must be supplied by solar arrays, backed by batteries in eclipse, and rejected by radiators, all of which must be launched. As we discuss in Section 3, the mass of the radiator panels partially offsets this advantage, but eliminating the refrigeration cycle also removes mechanical complexity and failure modes.

## 2.2 More Abundant Solar Power

Above the atmosphere, the solar irradiance is a steady 1,361 $W/m^2$. It is not attenuated by clouds or atmospheric absorption and has no diurnal variation, although it is interrupted by eclipse [7]. Space-grade triple-junction photovoltaic (PV) cells have efficiencies above 30%, which gives ~408 $W/m^2$ of electrical output (1,361 $W/m^2$ × 0.30) [26]. The critical variable is the *capacity factor*, which is the fraction of the orbit during which the arrays are illuminated.

In standard LEO at 400 km altitude, a satellite spends up to 39% of each 93-minute orbit (~36 minutes) in Earth’s shadow (Figure **3a**). This worst case occurs when the Sun lies in the orbit plane (Methods) [27]. Because the eclipse recurs on every orbit, continuous computing requires a large battery bank. For a 10 MW facility, carrying the full 10.2 MW load through each eclipse takes ~6.1 MWh. With a 90% round-trip efficiency, a 25% depth of discharge, and 190 Wh/kg at pack level, this requires ~144 t (metric tons) of lithium-ion batteries (Methods), which is about one-third of the total system mass. This penalty weighs heavily on the economics of orbital computing (Section 4.3).

The solution adopted by both the Google Suncatcher [8] and Starcloud [19] programs is the dawn–dusk SSO (Figure **3a**). At ~600 km altitude, with the orbit plane near the solar terminator, a spacecraft in this orbit is sunlit for 95.7% of the year, and the residual eclipses are seasonal instead of every orbit. At 600 km the sun-synchronous inclination is 97.8°, the value at which Earth’s oblateness precesses the orbit plane at the 0.986° per day needed to keep pace with the Sun (Methods) [27]. The plane is thus tilted 7.8° from polar, while the Sun’s declination swings ±23.4° over the year. The solar beta angle therefore falls below 66°, the value at which a 600 km orbit begins to intersect Earth’s shadow, for ~93 days around one solstice. Within that season, the eclipse grows to 21 minutes of the 97-minute orbit.

**Figure 3** shows the three orbits to scale. At an equinox (Figure **3a**) the dawn–dusk plane faces the Sun and clears Earth’s shadow. At a solstice (Figure **3b**), the shadow tilts with the Sun and the orbit’s polar arc near the south pole passes through it. Therefore, eclipses cannot be eliminated at this altitude. The dawn–dusk geometry becomes eclipse-free year-round only above ~1,400 km (Methods), where the trapped-proton radiation environment is harsher, so the 600 km choice trades a short eclipse season for a more benign environment. This orbit reduces the battery storage but does not eliminate it. A facility that computes through eclipse needs ~41 t of batteries. If we curtail compute during eclipse, less than 1 t is needed for housekeeping loads. The two policies reduce total system mass by 36% and 52%, respectively, compared with standard LEO (Section 4).

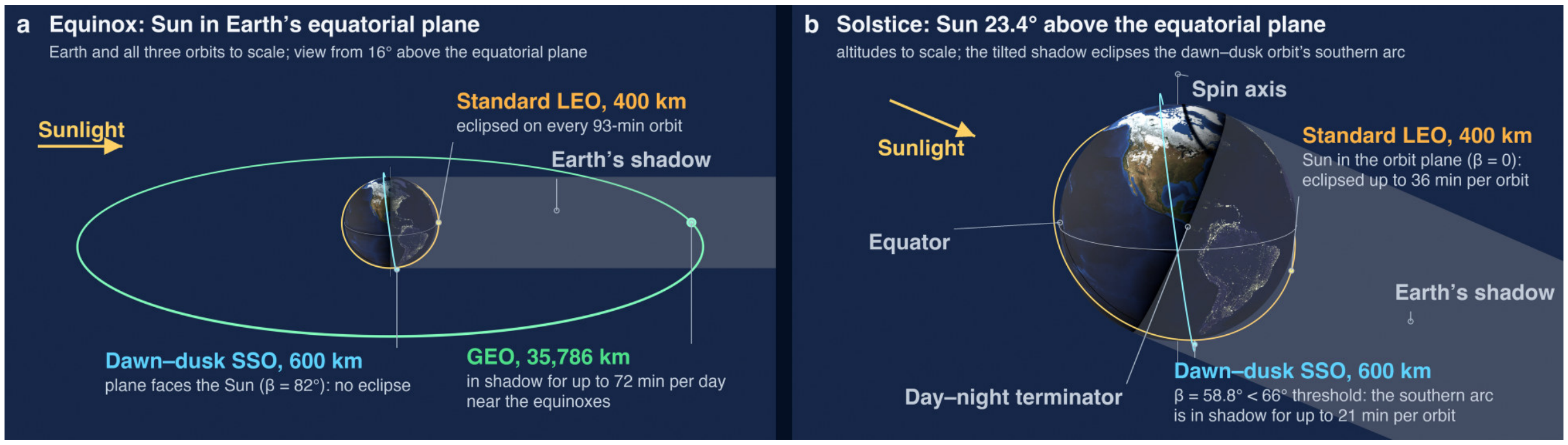

***Figure 3.*** *The three orbits considered, rendered to scale. (a) At an equinox, with the Sun in Earth’s equatorial plane.* GEO *(green, 35,786 km) crosses Earth’s shadow once per day for up to 72 min near the equinoxes. The dawn–dusk* SSO *(cyan, 600 km, 97.8° inclination) keeps its plane facing the Sun and is fully sunlit ($\beta = 82°$). Standard LEO (amber, 400 km; 51.6° inclination shown, with the Sun in the orbit plane) passes through the shadow on every 93-min orbit for up to 36 min. (b) At a solstice, with the Sun 23.4° above the equatorial plane, the shadow tilts with it and the beta angle* of the SSO *falls to 58.8°, below the 66° threshold at 600 km: the arc near the south pole is eclipsed for up to 21 min per orbit, a condition that persists for ~93 days around one solstice (Section 2.2, Methods). Thin* gray *lines mark the equator and spin axis; the shadow is drawn as a cylinder of Earth’s radius.*

The advantage over terrestrial solar power is large. Ground-based PV in favorable locations receives ~1,000 W/$m^2$ peak irradiance but achieves a capacity factor of only ~22%. At a 22% module efficiency, this yields an effective average of ~48 W/$m^2$ (1,000 × 0.22 × 0.22). In contrast, PV in dawn–dusk SSO delivers an average of ~368 W/$m^2$ (385 W/$m^2$ × the 95.7% sunlit fraction, at the ~53 °C operating temperature of Section 4.1), which is ~7.6× the terrestrial value. To supply 10.2 MW, an SSO facility requires ~27,000–34,000 $m^2$ of solar arrays (the lower value if compute is curtailed during eclipse, the higher if the arrays must also recharge full eclipse storage within each sunlit arc), compared with ~268,000 $m^2$ (~66 acres) on the ground. The ground value is an annual energy equivalent at the 13 MW terrestrial facility power, without storage (Methods).

Starcloud estimates that at long-term launch costs of ~$30/kg and solar-cell costs of ~$0.03/W, the amortized cost of orbital solar electricity could approach $0.002/kWh [19], which is well below the $0.04–0.08/kWh of terrestrial wholesale electricity. This figure is a projection by its source, not a result of our study, and it depends on the launch price and the array lifetime. Nevertheless, solar power in orbit, interrupted only by eclipse, has a higher capacity factor than at any terrestrial site.

## 2.3 Elimination of Evaporative Cooling Water

The third advantage of orbital computing is that it needs no cooling water. On Earth, evaporative cooling remains the dominant heat rejection method for large facilities. The industry-average water usage effectiveness is ~1.9 L/kWh [3], although leading operators report lower values, such as ~1.1 L/kWh for Google and ~0.3 L/kWh for Microsoft [25]. At the industry average, a 10 MW IT load consumes ~166,000 $m^3$ (~44 million gallons) per year (10 MW × 8,760 h × 1.9 L/kWh). At 1.1 or 0.3 L/kWh, the consumption falls to ~96,000 or ~26,000 $m^3$ per year.

In orbit, heat rejection is entirely radiative (Section 2.1), so no water is consumed. This advantage is not mainly economic. At the average U.S. industrial water rate of ~$1/$m^3$ [28], the 166,000 $m^3$ costs ~$0.17M per year, which is ~2% of the electricity cost of the same facility (Section 4.1). It is a resource and regulatory advantage, because water withdrawals are often concentrated in already water-stressed regions [29], and water use has become a leading source of community opposition to new data centers [3]. Dry (air-cooled) heat rejection on the ground also avoids evaporative water use, but at the cost of higher fan power and larger equipment.

The case for space data centers thus rests on three advantages: passive heat rejection at near-unity PUE, abundant and nearly continuous solar energy, and no cooling water. The following sections examine whether these advantages outweigh the challenges of orbital deployment.

# 3. The Engineering Challenges Facing Space Data Centers

The advantages outlined in Section 2 come with engineering obstacles. In this section, we examine three challenges from a thermal engineering perspective: the chip-to-radiator heat transport path in microgravity, the radiator mass and area required at data-center scale, and reliability in the orbital environment.

## 3.1 The Chip-to-Radiator Thermal Path

On Earth, data center cooling uses all heat transfer modes: conduction through thermal interface materials and cold plates, forced convection in air- or liquid-cooled channels, and evaporation of water. In microgravity, forced convection remains available within a contained fluid, but buoyancy-driven natural convection is absent, and the final heat rejection must be radiative. We therefore take the heat transport chain from the chip junction to the radiator surface to rely on conduction, heat pipes, and pumped liquid loops (Figure 1).

**Architecture and scale.** We keep the 10 MW of IT power as the reference load. It may be realized as one large platform or as a constellation of smaller nodes, and all announced programs propose the latter (Section 1). The distinction leaves most of our analysis unchanged, because the total radiator area, PV area, stored energy, and the masses derived from them are proportional to power and do not depend on how the computing hardware is partitioned. It does change the heat transport analyzed below and the mass of radiation shielding (Section 4.2). As a reference node, we take ~28 kW, which is the array power of the Starlink v2-mini bus that the Suncatcher study uses as its reference satellite [8]. This divides 10 MW among ~360 nodes. The 81-satellite cluster illustrated in the same study [8] would instead have ~123 kW per node, and a division into 1,000 nodes would have ~10 kW per node. The radiator planform per node is then ~25 $m^2$ at 28 kW, ~112 $m^2$ at 123 kW, and ~9 $m^2$ at 10 kW. In each case the chip-to-radiator distance is of order meters instead of the hundreds of meters of a single platform, and the facility-scale pumped network analyzed below is replaced by node-level heat pipes and loop heat pipes (LHPs). The single-platform case should therefore be read as an upper bound on the transport difficulty.

**Reference architecture.** We consider a hybrid heat transport architecture to be the most practical. Cold plates coupled to LHPs carry the heat from the chips to a rack manifold, and a pumped ammonia loop carries it from the rack manifold to the external radiator panels (Figure **4a**). This approach extends the ISS Active Thermal Control System [30, 31]. It combines passive transport over short distances with active, high-capacity transport over longer ones. In a constellation node the pumped loop spans meters, and in a single platform hundreds of meters. Table S1 compares the four transport options: heat pipes, LHPs, and single-phase and two-phase mechanically pumped fluid loops (MPFLs). The passive devices have extensive flight heritage but a short reach and a low capacity per unit. Single-phase MPFLs have ISS heritage but need a large flow at this scale. Two-phase MPFLs need the least flow but have the least heritage.

The temperature budget is critical. Because radiative heat rejection scales as $T^4$, any temperature drop between the chip and the radiator surface increases the required radiator area disproportionately. Consider a server chip with a maximum junction temperature of 85 °C (358 K), the limit most commonly applied to microprocessors [32, 33]. Cold plates are the established method for liquid cooling of server chips [32, 33]. We assume a temperature drop of ~7 K between the chip and the coolant leaving the cold plate, which gives ~351 K at the cold plate outlet (Figure **4b**). This is near the low end of the 5–18 K reported between the chip lid and the supply water in water-cooled servers [32]. Hot-water-cooled production systems have reported chip-to-coolant differences of ~15 K [34, 35]. The transport loop from the rack manifold to the radiator panel adds another 2–11 K, which is up to ~2 K for a two-phase loop and up to ~11 K for a single-phase loop. The radiator surface temperature is then 340–349 K. We adopt the lower end, 340 K, as the baseline. This baseline is also reached with a 15 K drop across the cold plate if the loop is two-phase ($358 - 15 - 2 = 341$ K). From Eq. (2), the net rejection of a double-sided panel in LEO is ~1,158 $W/m^2$ at 340 K and ~1,325 $W/m^2$ at 350 K (Figure 2b). A 10 K lower radiator temperature thus increases the required radiator area by ~15%, which directly increases the launch mass and cost.

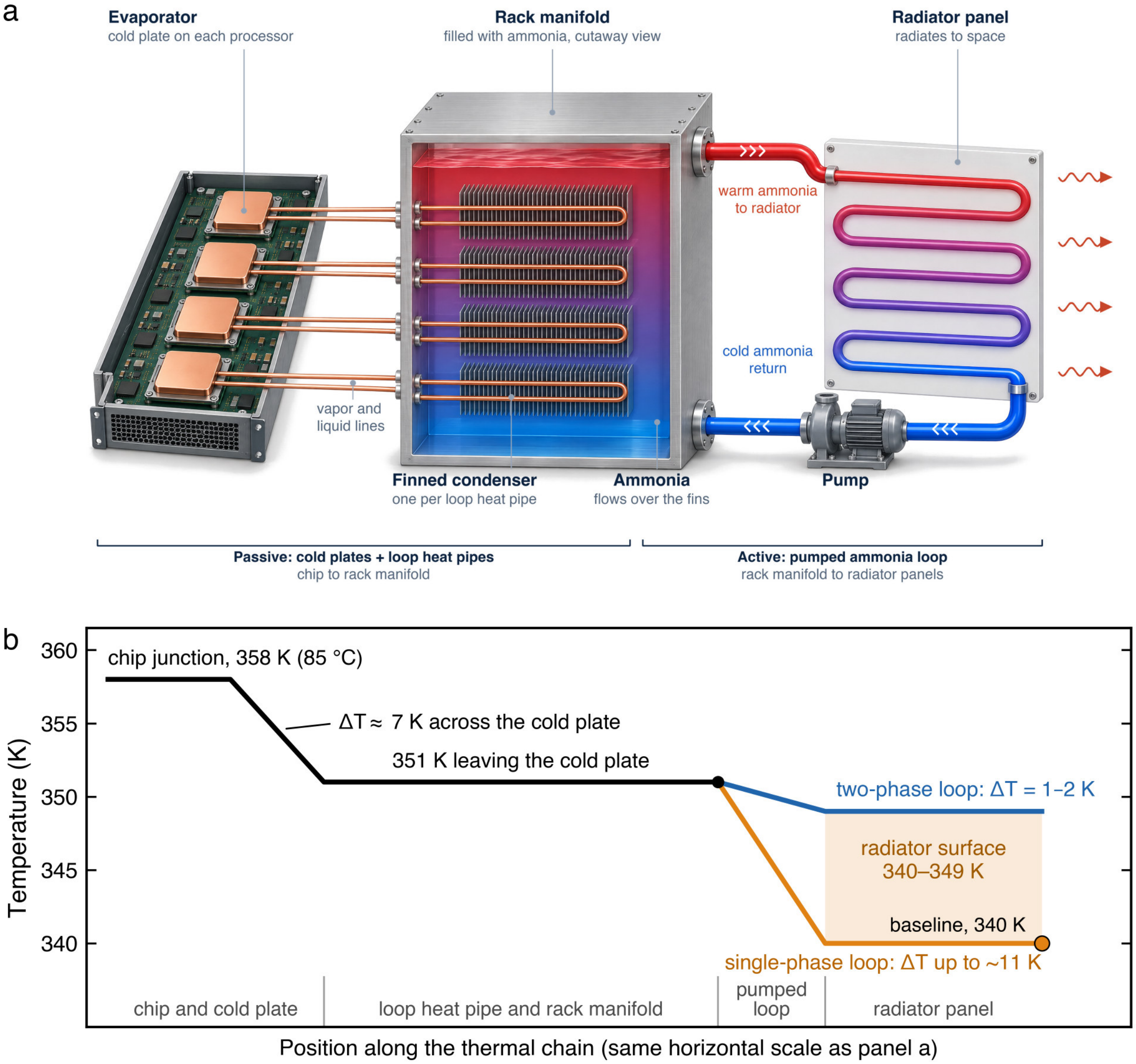

***Figure 4. Hybrid thermal transport architecture and its temperature budget.*** *(a) Schematic of the heat path from the processors to the radiator. A flat evaporator (the cold plate) on each processor feeds* an LHP*, whose vapor and liquid lines run to a finned condenser inside the rack manifold. Pumped ammonia flows over the condenser fins, carries the heat to the external radiator panel, and returns through the pump. The first stage (chip to rack manifold) is passive; the second (rack manifold to radiator panels) is actively pumped. (b) Temperature along the same path, drawn on the same horizontal scale as (a). The chip junction is set at 358 K (85 °C), and the temperature falls by ~7 K across the cold plate to 351 K. The pumped loop then lowers it by 1–2 K for a two-phase loop (blue) or by up to ~*11 *K for a single-phase loop (orange), so the radiator surface operates between 340 and 349 K (shaded band).*

**Loop heat pipes (passive transport).** Capillary-driven two-phase devices move heat with no pumping power and, unlike thermosyphons, do not rely on gravity to return the condensate, so they work in microgravity [7, 36]. A conventional heat pipe has an effective thermal conductivity of 10,000–100,000 W/(m·K) but is effective over only ~1–2 m. The LHP confines the wick to the evaporator and carries vapor and liquid in separate smooth lines, which extends the transport distance to 5–10 m [7]. LHPs have extensive flight heritage, but individual units typically carry 100 W to ~1 kW, with ground demonstrations reaching the low-kilowatt range [37, 38]. Microgravity also introduces failure modes that are absent in terrestrial operation. Kundan et al. [39] found that a wickless heat pipe flown on the ISS reached its performance limit not by dryout of the heated end, as expected from ground experience, but by flooding of that end with liquid. The flooding arose from the competition between the capillary return flow and thermocapillary (Marangoni) forces, and its temperature signature was nearly identical to that of dryout. Conventional heat-pipe models do not predict this limit, so orbital performance must be demonstrated in microgravity and not extrapolated from ground tests.

Unit capacity is a further limit. At ~3 kW per unit, which is the upper end of the ground demonstrations above, rejecting 10 MW with LHPs alone would require ~3,300 units. Whether this count is practical depends on the architecture. In a single platform, it means ~30 LHPs per 100 kW rack, each with its own evaporator interface and 5–10 m of transport line. This density is impractical, and mechanically pumped loops are the usual choice above a few kilowatts [7]. In a constellation, the same total is divided among the nodes, which gives ~10 units per 28 kW node. This count is within current practice, since communications satellites routinely embed tens of heat pipes in their radiator panels [7, 36].

**Pumped liquid loops (active transport).** The External Active Thermal Control System (EATCS) of the ISS is the most relevant flight system. It is a single-phase ammonia MPFL that rejects up to 70 kW through two independent loops of 35 kW each [30, 31]. Scaling this design to 10 MW with a transport temperature rise of 10 K requires an ammonia flow of $\dot{m} = Q/(c_{\mathrm{p}}\Delta T) \approx$ 211 kg/s, using the liquid heat capacity of 4.74 $\mathrm{kJ\ kg^{-1}\ K^{-1}}$ near 300 K [40]. Pumping this flow against an assumed 150 kPa pressure rise at a 60% pump efficiency takes ~88 kW, which is about 0.9% of the IT load (Methods). In a single platform, the 0.35 $\mathrm{m^3/s}$ volumetric flow would need main headers of 0.3–0.4 m in diameter at 3–4 m/s, and the first 200 m of header alone would hold 10–14 t of ammonia (Note S1). A single-platform single-phase loop is therefore very challenging. In a constellation, the flow per node is smaller by the number of nodes, and such large headers are not needed.

Two-phase ammonia loops are an alternative. They carry heat as latent heat (~1,170 kJ/kg) instead of the 47.4 kJ/kg of sensible heat that liquid ammonia carries over a 10 K rise, so the required flow drops by a factor of ~25. The phase change is also nearly isothermal, which limits the transport temperature drop to 1–2 K (Figure 4b). The temperature of a two-phase loop follows the saturation curve [41], and the saturation temperature of ammonia near 345 K changes by only

~1.3 K per 100 kPa of pressure drop [40] (Note S1). However, pumped two-phase loops have little flight heritage at this scale, and the prediction of flow regime, liquid–vapor distribution, and critical heat flux in microgravity remains unresolved [42].

For the hybrid architecture, we assign ~2 t to the pumped-loop subsystem, which includes the ammonia inventory, distribution piping, manifolds, and redundant pumps. This allowance is based on the ISS radiator tube geometry [43] and a modular layout of ~20 pumped two-phase loops (Note S2). The exact mass is uncertain, but it is a small term in the total mass budget (Section 4.4). This estimate is sized for a single platform, where the headers between the racks and the radiators are the longest. A constellation needs shorter headers but a pump pair for each node. We use the same value for both, since it is a small term in either case.

Partitioning the load into many nodes has costs that our analysis does not include. For example, each node needs its own avionics, station-keeping propellant, and optical terminals, so the bus overhead that a single platform pays once is repeated for each node, which would increase the total mass. However, a distributed architecture avoids the in-space assembly of a structure hundreds of meters across and allows incremental deployment. We do not attempt to resolve this trade-off, but we identify which results depend on the choice.

## 3.2 Radiator Mass and Area at Scale

The radiator is expected to be the largest thermal component of an orbital data center, and its size depends on the thermal environment of the orbit. In LEO, the nadir face of a radiator panel sees Earth (Figure 2a), which emits ~240 W/m$^2$ of infrared radiation and reflects ~30% of the incident sunlight, up to $0.30 \times 1{,}361 \approx 408$ W/m$^2$ on the sunlit side [17]. The view factor from the panel to Earth (Eq. 2) is 0.89 at 400 km and 0.84 at 600 km [7]. The albedo load varies along the orbit, and we weight it by an assumed orbit-average factor $k$. We set $k = 0.35$ in standard LEO, where the nadir face sees the sunlit disk for about 60% of each orbit, and $k = 0.20$ in dawn–dusk SSO, where it sees mainly the terminator. This weighting is not consequential per Eq. (2). The albedo term is only ~15 W/m$^2$ in LEO, and even $k = 1$ would lower the net rejection by only ~2.4%. We also assume an attitude that keeps both faces edge-on to the Sun (Figure 2a), so there is no direct solar load.

With these loads, the effective sink temperature of the nadir face, defined as the temperature of black surroundings that would deliver the same absorbed flux (Methods), is 247–252 K in LEO instead of the ~3 K of deep space. Analyses that model only a space-facing surface, including that of Aili et al. [16], miss this effect. For example, at 300 K the nadir face emits 413 W/m$^2$ but absorbs 206 W/m$^2$ from Earth, so its net rejection is only 207 W/m$^2$, about half of what a 3 K sink provides.

At 340 K, the double-sided panel rejects a net 1,158 W/m$^2$ in standard LEO (Section 2.1) and 1,175 W/m$^2$ at 600 km, where the Earth view factor is smaller. The 10.71 MW radiator sizing load (Section 4.1) therefore requires ~9,300 m$^2$ of planform area in standard LEO and ~9,100 m$^2$ in dawn–dusk SSO. For comparison, the ISS EATCS radiator panels are ~422 m$^2$ [31], so a 10 MW orbital data center needs >20× the ISS radiator area.

The large planform area means high launch mass. Current space-qualified radiators, which are aluminum honeycomb panels with embedded heat pipes, weigh 5–10 kg/m$^2$ of radiating surface, or 10–20 kg/m$^2$ of planform area for a double-sided panel [7, 36]. The ISS EATCS radiator assemblies were designed at 15.4 kg/m$^2$ of planform area, including flow headers and deployment mechanisms [43]. At this ISS-heritage value, the 9,100 m$^2$ radiator would weigh ~140 t. Our baseline instead assumes 5 kg/m$^2$ of planform area (~46 t). This is a target for future lightweight panels, not a demonstrated value. It is one-third of the ISS value. It lies between recent design estimates of 3.0–3.6 kg/m$^2$ for armored heat-pipe panels [44] and the goal of NASA’s current program for megawatt-class radiators, which is 6 kg/m$^2$ of planform area including the fluid transport [45].

Advanced radiator concepts could further reduce this mass. Liquid droplet radiators (LDRs) emit a sheet of fine droplets into space and collect them after they cool by radiation. They have been estimated to be 5–10× lighter than the lightest solid-surface radiators [46, 47]. Droplet generation and collection hardware has flown as experiments on Mir and the ISS [48], but no operational LDR has been demonstrated.

We now quantify the difference from the Starcloud proposal [19] mentioned in Section 1. For a double-sided radiator at 20 °C, that paper reports a net rejection of 633 W/m$^2$. It takes the load from Earth as only 14.5 W/m$^2$, because it uses a view factor of 0.25 and applies the solar absorptivity (0.09) to Earth’s infrared emission. However, a surface absorbs infrared radiation at its infrared emissivity (0.9), and the view factor at 600 km is $F = 0.84$ (Eq. 2). With these values, the load from Earth is ~190 W/m$^2$, most of which is infrared. At the same temperature, Eq. (2) gives a net rejection of 565 W/m$^2$, which is ~11% lower. The two calculations differ in two ways that partly cancel. Our load from Earth is ~175 W/m$^2$ higher, but the Starcloud paper includes 123 W/m$^2$ of direct sunlight on one face, which our edge-on baseline prevents.

Radiator coatings also degrade over the mission life. Ultraviolet radiation and charged particles in LEO increase the solar absorptivity of thermal control coatings such as AZ-93 and Z-93P from ~0.12–0.15 at the beginning of life to ~0.15–0.25 after 5–10 years [36]. In our edge-on configuration this matters little: raising $\alpha_s$ from 0.12 to 0.25 reduces the net rejection at 340 K by only ~1.4% in LEO and ~0.8% in SSO, because the absorbed albedo load is small compared with the emission. The penalty is larger for panels that receive direct sunlight. Designs that cannot hold the edge-on attitude must therefore budget for larger radiators.

### 3.3 Reliability

A spacecraft in standard LEO passes through Earth’s shadow on every ~93-minute orbit, which amounts to ~5,700 eclipse cycles per year and more than 27,000 cycles over the five-year operating life assumed in Section 4.3. Exposed surfaces can swing by more than 200 °C in each cycle, from +150 °C in direct sunlight to below −100 °C in the shadow [7]. Electronics inside an actively cooled loop see much smaller temperature swings. The hardware most affected is exposed, such as radiator panels, deployable structures, and the fluid loop during load transients.

Thermal cycling drives several failure modes (Figure **1b**). Differences in thermal expansion between silicon dies, copper traces, and substrates crack solder joints, which is already a leading reliability concern for terrestrial electronics [49]. Other credible failure paths include interconnect degradation, pump-out and dry-out of thermal interface materials [50, 51], warping of radiator panels, and seal degradation in fluid loops [52].

Mitigation is possible but adds mass. Phase change materials (PCMs) can buffer the temperature swings of individual components during eclipse transitions [53]. Storing the entire 10 MW heat output through a 36-minute eclipse would take ~100 t of PCM at a latent heat of ~200 kJ/kg [53], but this is only an upper bound, because the radiators keep rejecting heat in eclipse. Multi-layer insulation reduces the radiative coupling to the environment but also impedes heat rejection, and variable-conductance heat pipes and load shedding add complexity and thus degrade reliability [7, 36]. The most effective mitigation is the choice of orbit. In dawn–dusk SSO, eclipses occur only during a ~93-day season (Section 2.2), so the number of thermal cycles falls from ~5,700 to ~1,400 per year.

Micrometeoroid and orbital debris impact is another reliability risk (Figure **1b**). About 40,000 objects are tracked in orbit as of the end of 2024, and the population of debris larger than 1 cm is estimated to exceed 1.2 million [54]. The 600–800 km sun-synchronous band is among the most congested regions of LEO [54]. Mitigation options include Whipple-type bumper shields [55], segmented radiator panels with isolatable coolant loops, as in the two independent ISS loops [30, 31], and debris tracking with avoidance maneuvers. Engineering models put the flux of objects larger than 1 cm at 600–800 km at ~$10^{-5}$–$10^{-4}$ impacts per $m^2$ per year, and the flux of millimeter-class objects is one to two orders of magnitude higher [54, 56]. For the 9,100 $m^2$ radiator, whose mean projected area is about half of its planform, these fluxes imply on the order of one centimeter-class impact and tens to hundreds of millimeter-class impacts over five years. Perforation of some panels should therefore be expected and designed for.

Fluid loops can also fail without an impact (Figure **1b**). The ISS external ammonia loops have leaked several times, and the most thoroughly investigated leak was traced to defective quick-disconnect seals aggravated by on-orbit thermal cycling [52]. Loop reliability at scale is thus a system-level problem that calls for redundant loops.

Radiation is an additional factor. Total ionizing dose first affects memory in the computing hardware. Testing of Google’s Trillium TPU found irregularities in the high-bandwidth memory from ~2 krad(Si), less than three times the expected shielded five-year dose of ~750 rad(Si) [8]. The logic was robust to cumulative dose but not to single-event effects, which produced silent data corruption that must be caught by system-level error detection [8]. In power conversion, a single energetic ion can trigger burnout or gate rupture in a biased power MOSFET, but it can be managed by derating the operating voltage or selecting tolerant parts [57, 58]. The dose estimate assumes ~10 mm of aluminum-equivalent shielding [8], and we include its mass in Section 4.2. Because the most sensitive parts are few, the shielding can be concentrated on the memory stacks and power modules, and lightweight hydrogen-rich materials such as polyethylene (~14.4 wt% hydrogen) reduce the dose per unit mass more effectively than aluminum [59].

# 4. Semi-Quantitative Analysis

We now construct a reference case to compare terrestrial and orbital data centers on the same technical and economic metrics. This is not intended to be a detailed engineering design, but to identify the parameters that most strongly influence viability. We focus on the system mass because it sets the launch cost. Launch is the one cost of an orbital facility that has no terrestrial counterpart and that can be estimated from public information, and we compare it with the annual budget of the terrestrial facility in Section 4.3.

## 4.1 Reference Case of 10 MW IT Load

We use the 10 MW IT load as the reference case, which is representative of a mid-scale hyperscale module. The terrestrial baseline is the conventional chilled-water facility discussed in Section 2.1, with a PUE of 1.30 and thus 13.0 MW of total facility power. Its cooling towers consume ~166,000 $m^3$ of water per year (Section 2.3). At an assumed electricity rate of $0.07/kWh, which is slightly below the ~$0.08/kWh average U.S. industrial retail price [60], the annual electricity cost is ~$8.0M. We assume a construction cost of $125M, or $12.5 per watt of IT capacity, which lies within the $9.5–13.3 per watt reported for recent construction in the U.S. [61]. Note that this is a facility-level cost that excludes the IT hardware [62].

For the orbital cases, we compare the three orbits discussed in Section 2.2 (Figure 3): standard LEO (400 km, 92.6-minute period, eclipsed on every orbit for up to 36 minutes), dawn–dusk SSO (600 km, 96.7-minute period, eclipsed for up to 20.7 minutes per orbit on ~93 days around one solstice), and GEO (35,786 km, eclipsed for up to 72 minutes on ~90 days per year around the equinoxes). As discussed in Section 3.1, this is an aggregate load. The area, energy, and mass results do not depend on whether it is one platform or a constellation, except for the radiation shielding (Section 4.2).

We use three load definitions throughout. The IT load is 10 MW. The electrical load is 10.2 MW, which adds 2% of the IT load (~0.2 MW) for pumps, controls, and margin, about twice the ~88 kW of pumping power calculated in Section 3.1. This gives a PUE of ~1.02. The 2% allocation is a scenario assumption, and the cost result is insensitive to it (Section 4.4). The electrical load sets the sizes of the solar arrays and batteries, and all of it is rejected as heat. The radiator sizing load is 10.71 MW, which adds a 5% thermal allowance to the electrical load to cover battery cycling losses. These losses average ~0.44 MW over a worst-case LEO orbit and ~0.24 MW for SSO with full storage (Methods), so the allowance is larger than the losses. It is a sizing margin for the radiators only, not additional electrical demand.

For SSO, we evaluate two storage policies. In SSO-A, computing is curtailed during eclipse, and the batteries carry only the 0.2 MW housekeeping load. In SSO-B, the full 10.2 MW is sustained through the longest eclipse. In all cases, the storage is sized for the longest eclipse with a 90% round-trip efficiency, and the solar array is sized to carry the load and recharge the storage within the following sunlit arc (Methods). The depth of discharge is 25% for LEO, 50% for SSO, and 80% for GEO. These values are chosen to scale inversely with the ~5,700, ~1,400, and ~90 eclipse cycles per year of the three orbits, to preserve the battery life.

Our analysis indicates that the solar arrays do not need active cooling. They reject the sunlight that they do not convert from their own front and rear surfaces, and their equilibrium temperature is ~58 °C in standard LEO, ~53 °C in SSO, and ~33 °C in GEO (Methods). Because the efficiency of a 30%-class triple-junction cell falls by 0.23% per kelvin [63], the operating efficiency is 28.0–28.3% in low orbit and 29.7% in GEO. We size the arrays at these values, which enlarges them by 6–7% in low orbit and raises the total mass by ~2%. We assume that the arrays do not shadow or exchange radiation with the radiators.

The remaining mass inputs are assumed to be those in Table 1. Compute hardware is 5 kg/kW, which is a design target that we justify in Section 4.2. Radiators are 5 kg/m$^2$ of planform area (Section 3.2), and batteries are 190 Wh/kg at the pack level [64, 65]. Solar arrays are 2.5 kg/m$^2$, which is ~160 W/kg at the rated 408 W/m$^2$ and within the 150–250 W/kg range of current space-grade arrays [66]. Structure is assumed to be 20% of the subsystem sum, which is typical of spacecraft dry-mass fractions [67]. Thermal transport is 13.7 t. Section 4.2 discusses these inputs and estimates the radiation shielding separately.

**Table** 1**.** Reference case comparison for a 10 MW IT load across the terrestrial baseline and different orbital scenarios. Assumed inputs (targets, not demonstrated performance): compute hardware 5 kg/kW; radiators 5 kg/m$^2$ of planform area at 340 K, sized at 10.71 MW (10.2 MW nominal + 5% thermal allowance) in the simplified orbit-averaged environment of Section 3.2; batteries 190 Wh/kg at pack level with the stated depth of discharge; PV arrays 2.5 kg/m$^2$, sized at their operating-temperature efficiency (Section 4.1); structure 20% of subsystem mass; storage sized to the worst-case eclipse; radiation shielding is considered separately in Table S2. LEO is the standard 400 km orbit. SSO-A and SSO-B are the 600 km dawn–dusk orbit with computing curtailed in eclipse and with full storage, respectively. The effective sink temperature is that of the nadir face.

| Parameter | Terrestrial | LEO | SSO-A | SSO-B | GEO |
| --- | --- | --- | --- | --- | --- |
| **Operating conditions** | | | | | |
| Total power (MW) | 13.0 | 10.2 | 10.2 | 10.2 | 10.2 |
| PUE | 1.30 | 1.02 | 1.02 | 1.02 | 1.02 |
| Cooling method | Evap./chiller | Radiative | Radiative | Radiative | Radiative |
| Non-IT power (MW) | 3.0 | 0.2 | 0.2 | 0.2 | 0.2 |
| Cooling water ($10^3$ $m^3$/yr) | 166 | 0 | 0 | 0 | 0 |
| Grid electricity ($M/yr) | 8.0 | 0 | 0 | 0 | 0 |
| **Energy supply and storage** | | | | | |
| Maximum eclipse (min) | — | 36 | 20.7 | 20.7 | 72 |
| Eclipse load (MW) | — | 10.2 | 0.2 | 10.2 | 10.2 |
| Compute duty (%) | 100 | 100 | 95.7 | 100 | 100 |
| Depth of discharge (%) | — | 25 | 50 | 50 | 80 |
| PV area ($10^3$ $m^2$) | — | 45.85 | 26.64 | 34.49 | 26.73 |
| **Thermal management** | | | | | |
| Effective sink temp. (K) | ~300 | 252 | 247 | 247 | 101 |
| Radiator area ($10^3$ $m^2$) | — | 9.25 | 9.11 | 9.11 | 7.88 |
| **System mass budget (t)** | | | | | |
| Battery | — | 143.6 | 0.8 | 41.1 | 89.5 |
| PV array | — | 114.6 | 66.6 | 86.2 | 66.8 |
| Radiator | — | 46.3 | 45.6 | 45.6 | 39.4 |
| Compute hardware | — | 50.0 | 50.0 | 50.0 | 50.0 |
| Thermal transport | — | 13.7 | 13.7 | 13.7 | 13.7 |
| Structure | — | 73.6 | 35.3 | 47.3 | 51.9 |
| **Total mass (t)** | **—** | **441.8** | **212.0** | **283.9** | **311.2** |

Table 1 has three implications. First, the near-unity PUE matters more in orbit than on the ground. On the ground, the 3 MW of cooling overhead is bought as grid electricity. In orbit, it would have to be generated, stored through eclipse, and rejected by hardware that must be launched, so an orbital facility with a PUE of 1.3 would need ~27% larger arrays, batteries, and radiators. Second, the two SSO policies differ by 72 t, which comes from the storage, the extra array needed to recharge it, and their share of structure. The choice between them is an operational decision on whether ~380 hours of eclipse downtime per year (4.3% of the time) is acceptable. Third, the effective sink temperature varies from 252 K in standard LEO to 101 K in GEO, where Earth occupies only a small solid angle, but the radiator area changes only modestly. This is because the net rejection scales as $T_{\mathrm{rad}}^4 - T_{\mathrm{sink}}^4$, and the 340 K radiator temperature dominates the sink temperature.

## 4.2 Mass Budget Analysis

Figure 5 shows the mass budgets. In standard LEO, batteries are the largest contributor at 32.5% of the total mass, followed by the solar arrays at 26%. Radiators, which are often assumed to dominate the mass of space thermal systems, account for only 10.5% under the 5 $kg/m^2$ target. This share depends on that target. At the ISS-heritage 15.4 $kg/m^2$, the radiators would weigh ~142 t in standard LEO, nearly equal to the 144 t of batteries, and they would be the largest subsystem in SSO and GEO (Section 4.4). In SSO-A, the radiators, compute hardware, and solar arrays have similar masses, and the battery mass is negligible. The structure allowance is one-sixth of every total.

Three of the mass inputs need justification. First, the compute hardware is taken as 5 kg/kW (50 t). This is a design target, about half the mass per kilowatt of current commercial systems at the rack level: an air-cooled DGX H100 system is 12.8 kg/kW [68], and a liquid-cooled GB200 NVL72 rack is 11–12 kg/kW [69]. However, most of the rack mass is not compute hardware. The 18 liquid-cooled compute trays of that rack weigh ~28 kg each [70] and draw 6–7 kW each, which is 4–5 kg/kW. The rest is the rack frame, power shelves, network switches, and coolant manifolds, which an orbital node replaces with its own structure and power system (Note S3). Our target therefore corresponds to current liquid-cooled compute trays without the rack. Whether space-qualified hardware can match it is not established, and we examine heavier hardware in Section 4.4. Second, the thermal transport allowance of 13.7 t consists of 11.7 t for the ~3,300 server-level LHPs and ~2 t for the pumped loops (Section 3.1). The LHPs are assumed to weigh 3.5 kg each, or ~1.2 kg/kW. For comparison, a 4 m ammonia LHP prototype that carried 1.5 kW weighed 1.4 kg [71] (Note S2). Third, batteries are taken as 190 Wh/kg at the pack level, which corresponds to ~270 Wh/kg cells [64] and a ~70% cell-to-pack factor. For reference, production electric-vehicle packs average 55–58%, and the best reach 74% [65].

As a cross-check, a Starlink v2-mini satellite weighs 575 kg for an estimated ~28 kW of array power, or ~20 kg/kW including the bus and payload [8]. On the same basis, our SSO cases come to ~21 kg/kW. Dividing the SSO-A total into ~28 kW nodes gives ~589 kg per node (~2.6 t for 123 kW nodes and ~212 kg for 10 kW nodes), which is close to the mass of that satellite. The power-normalized system mass assumed here is thus consistent with a mass-produced small-satellite bus.

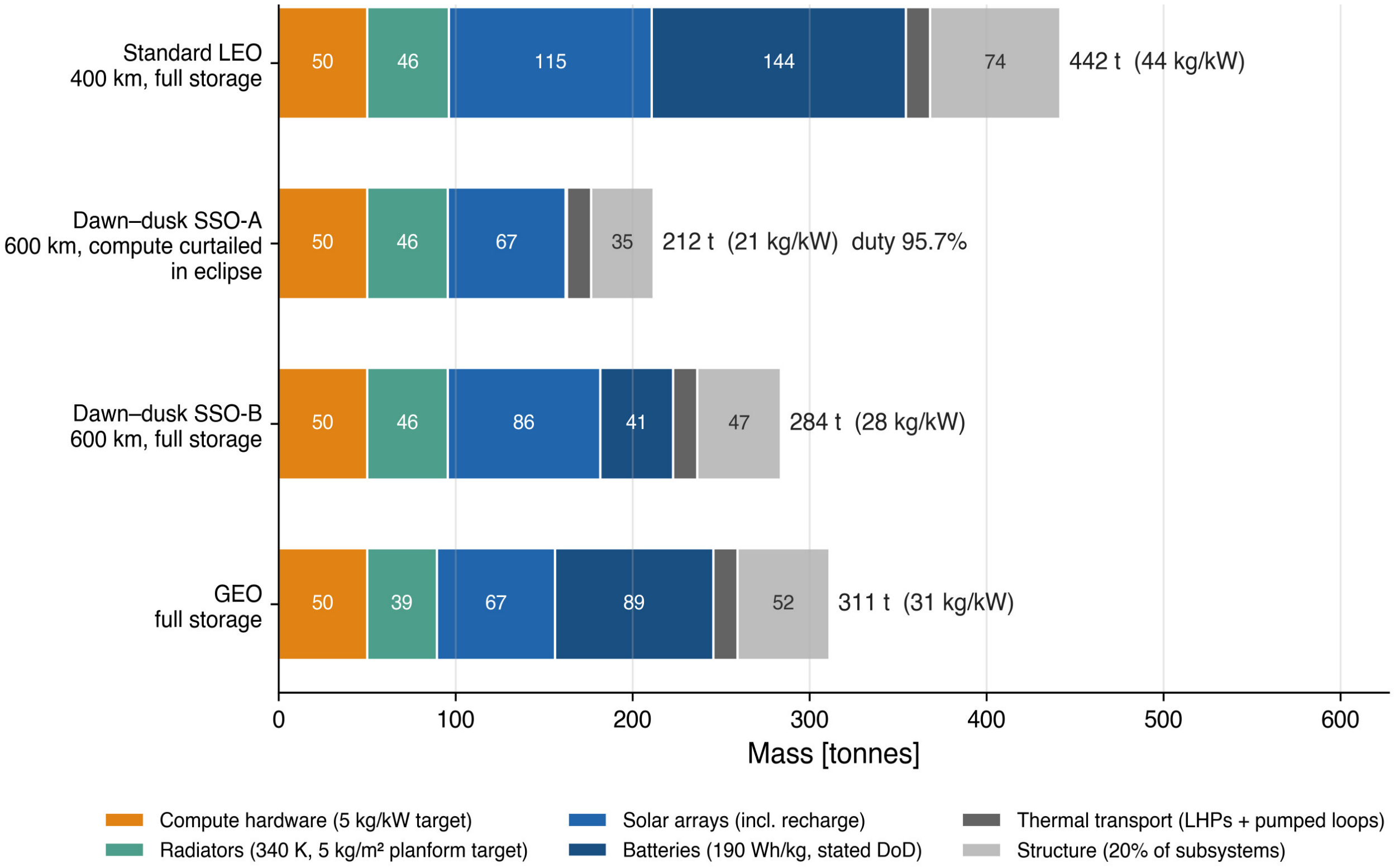

***Figure 5.*** *System mass budget for a 10 MW IT load in standard LEO, dawn–dusk SSO with compute curtailed in eclipse (SSO-A), dawn–dusk SSO with full eclipse storage (SSO-B), and GEO, under the assumed inputs of Table* 1 *(radiators sized at 10.71 MW; arrays sized at their operating-temperature efficiency).*

Dawn–dusk SSO reduces the battery mass but does not eliminate it. Sustaining the full load through the longest eclipse (SSO-B) still requires 41 t of batteries and 20 t of additional array to recharge them, and the total mass is 284 t, which is 36% below the 442 t of standard LEO. Curtailing compute during eclipse (SSO-A) removes almost all storage and gives 212 t, a 52% reduction, at the cost of ~380 hours of downtime per year (a duty fraction of 95.7%), which may be acceptable for AI model training. Orbit and storage policy together reduce more mass than any single technology change examined in Section 4.4. For example, even a massless radiator would reduce the standard LEO mass by only 13%. We note that this comparison uses a different depth of discharge for each orbit (Section 4.1). If both orbits used 50%, standard LEO would be 356 t, and SSO-B would still be 20% lighter.

During the SSO-A eclipses, one control option is to bypass the radiator loop and let the panels cool. A lumped energy balance for the 9,100 $m^2$ aluminum radiator (45.6 t, 41 MJ/K) gives a mean panel temperature that falls from 340 K to ~234 K over the 20.7-minute maximum eclipse, which is ~39 K above the freezing point of ammonia. Reheating the panels takes the equivalent of ~7 minutes of full-load heat (Methods). The detailed coolant behavior and restart control are outside the scope of this study.

GEO has the coldest sink and requires the smallest radiators (39.4 t vs. 45.6 t in SSO), but its 72-minute eclipses require 89 t of batteries even at an 80% depth of discharge. The total mass in GEO is 311 t, which is 10% above SSO-B and 47% above SSO-A. Delivery to GEO is also more expensive per kilogram (Section 4.3), which places GEO behind both SSO cases.

Radiation shielding is the one mass term that depends strongly on how the load is partitioned. We assume that the compute enclosure of each node is wrapped in the ~10 mm of aluminum-equivalent shielding used in the dose estimate of Section 3.3 (27 $kg/m^2$; Methods). The shield mass is then 4.9 t for a single 10 MW platform, 21 t for 81 nodes, 35 t for ~360 nodes, and 49 t for 1,000 nodes (Table S2). It grows with the number of nodes because the shield scales with the surface area of each enclosure, while the compute scales with the volume. With its share of structure, shielding raises the SSO-A total by 3% for a single platform and by 20% for ~360 nodes (212 to 254 t). These are upper-end estimates. Concentrating the shield on the dose-sensitive memory and power stages, or using hydrogen-rich composites, could reduce them substantially (Section 3.3).

## 4.3 Economic Comparison

We do not attempt a total cost of ownership for the orbital facility, because no public source establishes the cost of space-qualified compute hardware, integration, ground segment, or operations at this scale. Instead, we ask a narrower question that the mass budget can answer: what fraction of the annual budget of a terrestrial facility would be consumed by the launch cost of the orbital facility, when it is spread over the operating life of the hardware?

From the inputs of Section 4.1, the terrestrial budget is $23.0M per year. It consists of the $125M construction cost amortized over ten years ($12.5M/yr), electricity ($8.0M/yr), and maintenance at an assumed 2% of the construction cost per year ($2.5M/yr). The construction cost excludes the IT hardware, so the comparison excludes compute hardware on both sides. The launch cost of one deployment is taken as 1.2 × total system mass × launch price, where the 20% allowance covers replacement hardware and servicing payloads. We annualize the launch cost over a five-year operating life, the same period over which the Suncatcher study amortizes its hardware [8]. A ten-year life, which halves the annual launch cost, is reported as an optimistic sensitivity.

We treat launch prices as different scenarios. The $1,400/kg value is a full-payload-to-LEO normalization of Falcon Heavy pricing [13, 14], and $200/kg is a projected Starship-class value [15]. For GEO, we use $3,000/kg and $1,000/kg. These are optimistic, because the payload of a launcher to geostationary transfer orbit (GTO) is roughly one-third of its LEO payload (8,300 vs. 22,800 kg for Falcon 9 [72]), and raising the orbit from GTO to GEO leaves only ~56% of the transfer-orbit mass (Methods) [27]. The annual terrestrial budget minus the annualized launch cost is the maximum that all non-launch orbital costs could total per year for the orbital facility to match the terrestrial one (Table 2).

**Table** 2**.** Launch-cost allowance against the terrestrial annual budget ($23.0M/yr: the $125M construction cost amortized over ten years, $8.0M/yr of electricity, and $2.5M/yr of maintenance) for each orbital scenario under two launch-price scenarios: $1,400/kg, a full-payload-to-LEO normalization of Falcon Heavy pricing [13, 14], and a hypothetical $200/kg Starship-class value [15]; GEO cases use GTO-class delivery scenarios that exclude subsequent orbit raising. Launch cost is for one deployment (1.2 × mass × price) and is annualized over the assumed five-year operating life; with a ten-year life the annualized cost and its share halve, and the launch-price ceiling (the price at which the annualized launch cost equals the annual budget) doubles. Allowable non-launch cost = annual budget − annualized launch cost on the nameplate budget (for SSO-A, the value per delivered compute-hour, budget × duty fraction − launch, is given in parentheses); negative values mean launch alone exceeds the budget. The construction budget excludes IT hardware, so the residual is an illustrative allowance for the orbital facility excluding compute hardware.

| Scenario | Mass (t) | Launch price ($/kg) | Launch cost ($M total; $M/yr) | Cost ratio | Allowable non-launch cost ($M/yr) | Launch-price ceiling ($/kg) |
| --- | --- | --- | --- | --- | --- | --- |
| **Terrestrial (budget)** | — | — | — | 1.00 | — | — |
| **Standard LEO** | 442 | 1,400 | 742 (148) | 6.46 | −125 | 217 |
| | | 200 | 106 (21.2) | 0.92 | 1.8 | |
| **Dawn–dusk SSO-A** | 212 | 1,400 | 356 (71.2) | 3.10 | −48 | 452 |
| | | 200 | 51 (10.2) | 0.44 | 12.8 (11.8) | |
| **Dawn–dusk SSO-B** | 284 | 1,400 | 477 (95.4) | 4.15 | −72 | 337 |
| | | 200 | 68 (13.6) | 0.59 | 9.3 | |
| **GEO** | 311 | 3,000 | 1,120 (224) | 9.76 | −201 | 308 |
| | | 1,000 | 373 (74.7) | 3.25 | −52 | |

*Notes: The terrestrial annual budget is $23.0M/yr. Values in parentheses in the launch-cost column represent annualized launch costs over a five-year operating life. The cost ratio is defined as the annualized launch cost divided by the terrestrial annual budget. For SSO-A, the allowable non-launch cost adjusted for the compute duty fraction is given in parentheses.*

At $1,400/kg, the annualized launch cost alone exceeds the terrestrial annual budget in all orbital cases. However, at $200/kg, launch consumes 44% of the budget for SSO-A and 59% for SSO-B, which leaves $12.8M and $9.3M per year for all other orbital costs excluding compute hardware. Because SSO-A does not compute during eclipse, its allowance on an equal-compute-hour basis is $11.8M per year. Standard LEO consumes 92% of the budget even at $200/kg and leaves only $1.8M per year, so it is not attractive at either price.

We define the launch-price ceiling as the price at which the annualized launch cost alone consumes the entire annual budget, which is the annual budget × operating life ÷ (1.2 × total mass). As listed in Table 2, the ceiling is $452/kg for SSO-A, $337/kg for SSO-B, $217/kg for standard LEO, and $308/kg for GEO. With shielding for ~360 nodes, the SSO-A ceiling falls to $377/kg (Table S2). With a ten-year life, the ceilings double. With construction amortized over fifteen years instead of ten, the annual budget falls to $18.8M and every ceiling falls by 18%.

For comparison, the SSO-A launch cost at $200/kg is ~$1,000 per kW of IT load per year, including the replacement allowance. This is close to the ~$810/kW/yr that Agüera y Arcas et al. derived for a Starlink v2-class satellite at the same price and life [8]. They compared it with the terrestrial electricity cost alone ($570–3,000/kW/yr), while our budget also includes amortized construction and maintenance (~$2,300/kW/yr in total).

## 4.4 Sensitivity Analysis

Launch price is the most sensitive parameter in our analysis. From the above discussion, SSO is the most viable orbit for space data center deployment, so we focus on the two scenarios of SSO here. Reducing the launch price from $1,400/kg to $200/kg moves SSO-A from 3.1× the annual terrestrial budget to 44% of it (Table 2). The operating life impacts the cost in the same way, and a ten-year life would directly halve the annualized launch cost. All other inputs act through the system mass, and they usually do not change the cost as much as these two factors. For example, across the whole 1–15.4 kg/m$^2$ range of radiator specific mass, the launch-price ceiling moves only from ~$570/kg to ~$295/kg for SSO-A and from ~$400/kg to ~$240/kg for SSO-B (Figure S1).

Figure 6 shows the change in the annualized launch cost at $200/kg for SSO-A and SSO-B when each input in our model is varied by ±10% with all others fixed. Among the inputs that act through mass, the radiator temperature is the strongest in both cases. For SSO-A, a 10% lower temperature (306 K) raises the cost by 17.1%, while a 10% higher temperature lowers it by 9.0%. The asymmetry arises because the required area scales as $1/(2\varepsilon\sigma T^4 - q_{\mathrm{env}})$ (Eq. 2), where $q_{\mathrm{env}} = F(\varepsilon q_{\mathrm{IR}} + \alpha_{\mathrm{s}} a S k)$. The cell efficiency (+4.5% for a 10% lower efficiency) and array areal density (±3.8%) come next, and all other inputs change the SSO-A cost by less than 3%. Radiation damage also lowers the cell efficiency over the mission. The cell data sheet gives an efficiency ~11% lower (29.0% to 25.8%) after a 1 MeV electron fluence of $10^{15}$ cm$^{-2}$ [63]. The baseline arrays are sized at the beginning-of-life efficiency, and the end-of-life case is examined below. The battery inputs have almost no effect on SSO-A (~0.1% or less), but they become noticeable for SSO-B (+1.9% each for a 10% lower specific energy or depth of discharge), which stores the full load through eclipse. An independent bottom-up cost model of orbital AI training clusters also found launch price to be the largest lever, followed by radiator areal density and radiator temperature [24].

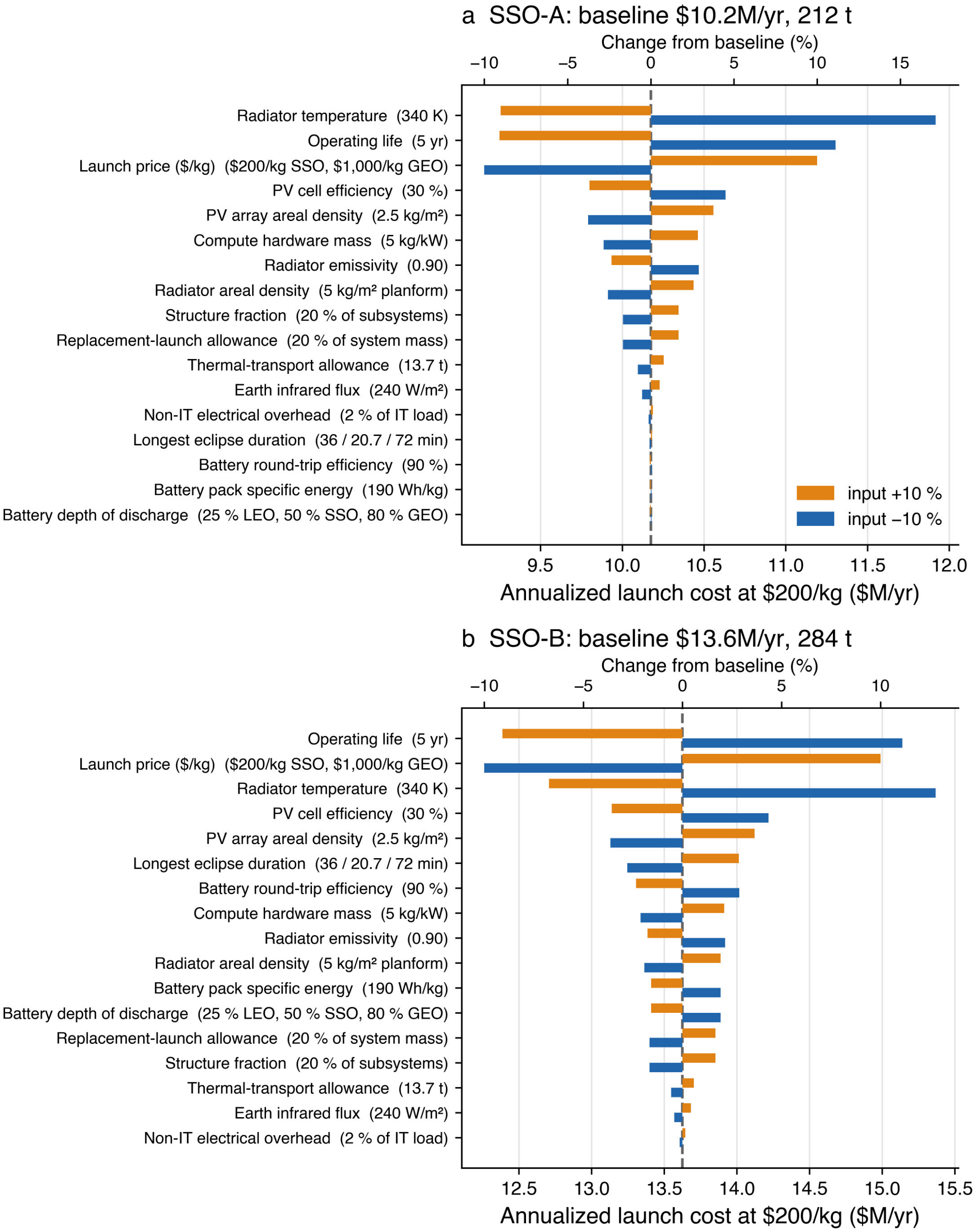

***Figure** 6**.** One-at-a-time sensitivity of the annualized launch cost in the hypothetical $200/kg scenario (1.2 × mass × price ÷ 5-year life) for (a) SSO-A and (b) SSO-B. Each pair of bars shows the cost when one input is raised (orange) or lowered (blue) by 10% with all other inputs at their baseline values (Table 1); the dashed line is the baseline cost ($10.2M/yr for SSO-A, $13.6M/yr for SSO-B) and the bars are ordered by the size of the swing.* Each bar is a full recalculation of the model. *Radiator temperature is asymmetric because the required area scales as* $1/(2\varepsilon\sigma T^4 - q_{env})$ *(Eq. 2).* Launch *price, operating life, and the replacement allowance act on the cost directly, and all the* other *inputs* act *through mass.*

Figure 6 shows only the response near the baseline. Several inputs are uncertain by much more than 10%, and their full ranges matter. Varying the radiator specific mass from 1 $kg/m^2$ to the ISS-heritage 15.4 $kg/m^2$ changes the total mass by −21% to +54% for SSO-A and by −15% to +40% for SSO-B. At the upper bound, the radiator (~140 t in SSO) becomes the largest subsystem. The compute hardware mass has a comparable effect (−14% to +44% for SSO-A over 2.5–12.8 kg/kW). The battery parameters matter most for standard LEO, where 150 Wh/kg adds 10% to the total mass and a 50% depth of discharge reduces it by 20%. The thermal transport allowance of 13.7 t is 3–6% of the total masses, and doubling it would add 4–8%. Sizing the arrays for the end of life would add 2–3% to the total mass if radiation has degraded the cells by 7% (a fluence of $5 \times 10^{14}$ 1 MeV electrons per $cm^2$ [63]), and 3–5% if it has degraded them by 11% ($10^{15}$ $cm^{-2}$).

A higher radiator temperature is an effective way to reduce mass. Raising it from 340 K to 380 K reduces the required radiator area by ~40% (Eq. 2). However, this requires processors designed for higher junction temperatures, which trades thermal margin for mass and calls for co-design between semiconductor and spacecraft thermal engineers [73].

Lighter components would help as well. We treat thin-film solar arrays at 1,000 W/kg (0.41 $kg/m^2$ instead of 2.5 $kg/m^2$), compared with 150–250 W/kg for current space-grade arrays [66], as an advanced-case target. Combined with LDRs at ~1 $kg/m^2$, they would reduce the total mass to ~100 t for SSO-A and ~150 t for SSO-B, a 52% and 46% reduction, respectively, and the launch-price ceilings would rise to ~$940/kg and ~$620/kg at the five-year life ($1,890 and $1,250/kg at ten years; Methods). These are still below $1,400/kg unless the longer life is also achieved. Other technologies, such as solid-state batteries with higher specific energy and cycle life, could reduce the battery mass where the load is carried through eclipse [64].

## 5. Summary and Outlook

Our analysis shows that the feasibility of orbital data centers depends mainly on three factors: launch cost, orbit selection, and radiator technology. Under the lightweight-radiator baseline, the dominant mass driver becomes the batteries and the recharge array needed for eclipse. Batteries account for 32.5% of the total mass in standard LEO. Dawn–dusk SSO reduces this penalty but, contrary to the common description of this orbit as eclipse-free, does not remove it. The operator must choose between carrying 41 t of batteries (SSO-B) and curtailing compute for ~4% of the year (SSO-A). These choices reduce the total mass by 36–52% compared with standard LEO and raise the launch-price ceiling from $217/kg to $337–452/kg at an assumed five-year life. These conclusions do not depend on whether the load is a single platform or a constellation, with two exceptions: internal heat transport is easier in a constellation, and radiation shielding is heavier (~20% of the SSO-A total for ~360 nodes vs. 3% for a single platform).

Thermal management is not the dominant mass driver, but it sets several engineering constraints. First, the effective sink temperature of the Earth-facing side of a radiator in LEO is ~247–252 K, instead of the commonly mentioned 3 K, which reduces the net rejection of a double-sided panel at 340 K by ~15%. Second, the temperature drop of 9–18 K from the chip junction to the radiator surface is very important, because each kelvin lost increases the required radiator area by ~1.4% (Eq. 2). Third, the ISS thermal control system rejects 70 kW, about 140 times less than 10 MW, and the hybrid architecture of LHPs and pumped ammonia loops has not been demonstrated at this scale in orbit. In addition, the radiator areal density must improve about threefold over the ISS assemblies in our proposed baseline. At the ISS-heritage value, the radiator would be the largest subsystem in SSO and GEO.

Several technologies could change this picture. LDRs could reduce the radiator mass from ~46 t to ~5–10 t if they mature to flight readiness [46, 47], and thin-film solar arrays would reduce the array mass [66]. If processors could operate reliably at junction temperatures of 105–120 °C instead of 85 °C, the radiators could run at ~360–375 K and reject 30–56% more heat per unit area (Eq. 2). Variable-emissivity coatings, such as thermochromic $VO_2$ films that modulate the radiated flux from ~136 to ~444 $W/m^2$ [74], could provide adaptive thermal control without mechanical actuators. Radiation shielding also provides opportunities for materials innovation. For example, highly oriented polyethylene is hydrogen-rich, which gives it a high stopping power per unit mass for energetic protons and heavy ions [59, 75], and its thermal conductivity along the chain direction has been measured above 100 W/(m·K) in nanofibers [76], so the same panel could shield, carry load, and spread heat, provided that it is protected from atomic oxygen and kept below its softening temperature.

Overall, orbital data centers in dawn–dusk SSO are thermally feasible in principle. The required radiator area (~9,100 $m^2$ of planform) is large but not prohibitive, and the PUE of ~1.02 is an important advantage over terrestrial facilities. Their economics, however, remain undetermined. At $1,400/kg, the launch cost alone, spread over a five-year hardware life, is three to four times the annual budget of a comparable terrestrial facility. At a projected $200/kg, launch would consume 44–59% of that budget and leave ~$9–13M per year for all other orbital costs. We do not have enough public information to assess whether this allowance is sufficient. The one bottom-up estimate that we are aware of places orbital AI training clusters at 1.1 to 12 times the cost of terrestrial capacity [24]. The competitiveness of orbital data centers therefore depends on the non-launch costs, including the cost of the space-qualified hardware itself, and on whether the thermal engineering can be scaled from the 70 kW of the ISS to much larger scales in an environment where maintenance is impractical.

## Methods

All quantities in Tables 1, 2, and S2 and Figures 2b, 5, 6, and S1 are computed by a short, self-contained code from the inputs stated in the text and in Table 1; the code and the results file it writes will be deposited in a public repository upon publication (Data and code availability). The governing relations are summarized here so that the results can be checked without the code. Figure 3 is rendered in Blender from the same orbital elements.

**Orbit geometry.** For a circular orbit of radius $r_{\mathrm{orb}} = R_{\mathrm{E}} + h$, the period is $T_{\mathrm{orb}} = 2\pi(r_{\mathrm{orb}}^3/\mu)^{1/2}$. The orbit plane is sun-synchronous when the nodal precession driven by Earth’s oblateness equals the mean motion of the Sun, 0.9856° per day [27]:

$$\mathrm{d}\Omega/\mathrm{d}t = -(3/2)\, J_2\, n\, (R_{\mathrm{E}}/r_{\mathrm{orb}})^2 \cos i \tag{3}$$

where $n = 2\pi/T_{\mathrm{orb}}$ is the mean motion and $J_2 = 1.0826 \times 10^{-3}$ is Earth’s oblateness coefficient; solving for $i$ gives 97.8° at 600 km. The solar beta angle $\beta$ is the angle between the Sun vector and the orbit plane; for the dawn–dusk orientation the ascending node is held 90° from the Sun’s right ascension and $\beta$ is evaluated daily over one year. The orbit intersects Earth’s shadow when $|\beta| < \beta_{\mathrm{crit}} = \arcsin(R_{\mathrm{E}}/r_{\mathrm{orb}})$, and the eclipsed fraction of the orbit is

$$f_{\mathrm{e}} = (1/\pi) \arccos\{[1 - (R_{\mathrm{E}}/r_{\mathrm{orb}})^2]^{1/2}/\cos \beta\} \tag{4}$$

Storage is sized to the longest eclipse $t_{\mathrm{e}} = f_{\mathrm{e}}T_{\mathrm{orb}}$: $\beta = 0$ for standard LEO (36.1 min at 400 km), the seasonal minimum $\beta = 58.8°$ for the 600 km dawn–dusk orbit (20.7 min), and 72 min for GEO. The eclipse season vanishes when the annual minimum of $\beta$ exceeds $\beta_{\mathrm{crit}}$, which for the dawn–dusk geometry occurs above ~1,400 km.

**Radiator.** The net rejection of a double-sided panel is Eq. (2) with $F = [R_{\mathrm{E}}/(R_{\mathrm{E}} + h)]^2$; the effective sink temperature of the nadir face is $T_{\mathrm{sink}} = [F(\varepsilon q_{\mathrm{IR}} + \alpha_{\mathrm{s}} a S k)/\varepsilon\sigma]^{1/4}$. The planform area is $A_{rad} = Q_{rej}/q_{net}$ with $Q_{rej} = 1.05 \times 10.2$ MW, and the radiator mass is $A_{rad}$ times the assumed areal density.

**Transport.** For the single-phase reference, $\dot{m} = Q/(c_p \Delta T)$ with $c_p = 4.74$ kJ $kg^{-1}$ $K^{-1}$ and $\rho = 600$ kg $m^{-3}$ for liquid ammonia near 300 K [40]; pumping power is $P_{pump} = \Delta p \dot{m}/(\rho \eta_p)$ with $\Delta p = 150$ kPa and $\eta_p = 0.6$; header diameter follows from the volumetric flow at 3–4 m/s, and inventory from the header cross-section, length, and $\rho$ (Note S1). The two-phase estimate uses a latent heat of 1,170 kJ/kg.

**Storage and power.** The eclipse energy is $E_e = P_e t_e$, where $P_e$ is the load carried through eclipse (10.2 MW, or 0.2 MW of housekeeping under the curtailed policy). Installed capacity is $E_s = E_e/\eta_{rt}$ with $\eta_{rt} = 0.9$, and battery mass is $M_{batt} = E_s/(\mathrm{DoD} \times e_{pack})$ with $e_{pack} = 190$ Wh/kg and the depths of discharge of Table 1. The array must carry the load and recharge storage within the sunlit arc $t_{sun} = T_{orb} - t_e$:

$$A_{PV} = (P_{total} t_{sun} + E_s)/(\eta_{PV} S \, t_{sun}) \tag{5}$$

with $\eta_{PV}$ the operating efficiency (0.30 at the 28 °C rating, derated below), $S = 1,361$ $W/m^2$, and 2.5 $kg/m^2$ of array. The terrestrial energy-equivalent area is 13 MW/(1,000 $W/m^2$ × 0.22 × 0.22).

**Mass and cost.** Compute hardware is 5 kg/kW; thermal transport is 2 t of pumped loops plus 3,333 LHPs at 3.5 kg; structure is 20% of the subsystem sum. Launch cost for one deployment is 1.2 × total mass × price per kilogram, and its annualized value is that quantity divided by the operating life $L = 5$ years (10 years as a sensitivity). The terrestrial annual budget is \$125M/10 yr + \$8.0M + 0.02 × \$125M ≈ \$23.0M/yr, where \$8.0M is 13 MW × 8,760 h × \$0.07/kWh and the construction cost is amortized straight-line over 10 years (15 years, giving \$18.8M/yr, as a sensitivity). The launch-price ceiling is the annual budget × $L$ divided by 1.2 × total mass. The lumped eclipse transient of Section 4.2 integrates $\mathrm{d}T/\mathrm{d}t = -(2\varepsilon\sigma T^4 - F\varepsilon q_{IR})A_{rad}/C$, with $C$ the heat capacity of the aluminum panel field at 900 J $kg^{-1}$ $K^{-1}$.

**Array temperature, shielding, and GEO delivery.** The array operating efficiency is $\eta_{PV} = \eta_0[1 + \gamma(T_{PV} - 301\ \mathrm{K})]$ with $\eta_0 = 0.30$ and $\gamma = -0.0023$ $K^{-1}$, from the 28 °C temperature coefficients of maximum-power voltage and current of a 30%-class triple-junction cell [63]. $T_{PV}$ solves the array’s two-sided energy balance, $(\varepsilon_f + \varepsilon_b)\sigma T_{PV}^4 = \alpha_{PV}S - \eta_{PV}S + F(\varepsilon_b q_{IR} + \alpha_b aSk)$, with $\alpha_{PV} = 0.91$ [63], $\varepsilon_f = \varepsilon_b = 0.85$, $\alpha_b = 0.90$, and the rear face assumed, conservatively, to see Earth with the nadir view factor F; this gives 58 °C in standard LEO, 53 °C in SSO, and 33 °C in GEO. The shielding mass for $N_{node}$ nodes is $N_{node} \times 6V^{2/3} \times \rho_{Al} t_{shield}$ with $V = (10\ \mathrm{MW}/N_{node})/(125\ \mathrm{kW}) \times 1.6\ \mathrm{m}^3 \times 1.3$, $\rho_{Al} = 2,700$ kg $m^{-3}$, and $t_{shield} = 10$ mm, carried with the 20% structure allowance. Raising a payload from a 27° transfer orbit to GEO requires ~1.8 km/s, and the rocket equation with a specific impulse of 320 s leaves $\exp[-1,800/(320 \times 9.81)] \approx 0.56$ of the transfer-orbit mass [27].

## Resource availability

**Lead contact.** Requests for further information and resources should be directed to and will be fulfilled by the lead contact, Tengfei Luo (tluo@nd.edu).

**Materials availability.** This study did not generate new materials.

**Data and code availability.** The model script and the results file from which every number in the tables and figures is generated will be deposited in a public repository with a persistent identifier upon publication.

### Acknowledgments

This work received no external funding.

### Author contributions

Conceptualization, T.L.; methodology, T.L.; validation, S.M.; formal analysis, T.L. and Y.L.; visualization, T.L. and Y.L.; writing – original draft, T.L. and Y.L.; writing – review & editing, T.L., Y.L., and S.M.

### Declaration of interests

T.L. is a co-founder of DeepThermo LLC, which specializes in microelectronics thermal modeling. The other authors declare no competing interests.

## Declaration of generative AI and AI-assisted technologies in the manuscript preparation process

During the preparation of this work the authors used OpenAI GPT Image models to generate the explanatory artwork in Figures 1, 2a, and 4a, and large language models to assist with language editing and manuscript revision. The illustrations are schematic; the authors specified their content, added all labels, arrows, and call-outs, and verified that they represent the architectures described in the text. No generative AI tool was used to create or alter any data figure: Figures 2b, 5, 6, and S1 are produced directly by the analysis code, Figure 4b is drawn by script from the temperatures stated in the text, and Figure 3 is rendered in Blender from the stated orbital elements. AI tools also assisted in writing the analysis code, which the authors checked. The authors reviewed and edited all content and take full responsibility for the content of this article.

# Supplemental Information

# Data Centers in Space: A Thermal and Energy Assessment of Orbital Computing

Tengfei Luo, Yang Liu, and Seunghyun Moon

## Note S1. Sizing of the single-phase and two-phase ammonia loops, related to Section 3.1 and Methods

**Single-phase loop.** The mass flow that carries $Q = 10$ MW with a coolant temperature rise of $\Delta T = 10$ K is

$$\dot{m} = Q/(c_\mathrm{p}\Delta T) = 10\ \mathrm{MW}/(4.74\ \mathrm{kJ\ kg^{-1}\ K^{-1}} \times 10\ \mathrm{K}) = 211\ \mathrm{kg/s}$$

where $c_\mathrm{p}$ is the heat capacity of liquid ammonia near 300 K [S1]. With a liquid density of $\rho = 600\ \mathrm{kg/m^3}$, the volumetric flow is $\dot{V} = \dot{m}/\rho = 0.352\ \mathrm{m^3/s}$. For a pressure rise of $\Delta p = 150$ kPa and a pump efficiency of $\eta_\mathrm{p} = 0.6$, the pumping power is $P_\mathrm{pump} = \Delta p\dot{V}/\eta_\mathrm{p} = 88$ kW, which is 0.9% of the IT load.

In a single platform, this flow passes through main headers. For a liquid velocity $v$, the flow area of a header is $A = \dot{V}/v$, its inner diameter is $D = (4A/\pi)^{1/2}$, and it holds a mass $\rho A$ of ammonia per unit length. The table below gives the values for the 3–4 m/s used in the main text. They are the 0.3–0.4 m diameter and the 10–14 t per 200 m quoted in Section 3.1. The header walls, the branch lines, and the radiator tubes are not included.

| Liquid velocity (m/s) | Flow area ($m^2$) | Inner diameter (m) | Ammonia per meter of header (kg/m) | Ammonia in 200 m of header (t) |
| --- | --- | --- | --- | --- |
| 3 | 0.117 | 0.39 | 70 | 14.1 |
| 4 | 0.088 | 0.33 | 53 | 10.5 |

**Two-phase loop.** If the heat is carried as latent heat, the flow is $\dot{m} = Q/h_\mathrm{fg} = 10\ \mathrm{MW}/(1{,}170\ \mathrm{kJ/kg}) = 8.5$ kg/s, which is ~25 times lower. Both $c_\mathrm{p}$ and $h_\mathrm{fg}$ are evaluated near 300 K. At the 340–350 K loop temperature, the latent heat is lower and the liquid heat capacity is higher, so the ratio of the two flows is somewhat smaller.

The fluid in a two-phase loop stays on its saturation curve, so the temperature drop along the loop is set by the pressure drop. The Antoine equation for ammonia, $\log_{10}(p_\mathrm{sat}/\mathrm{bar}) = A - B/(T + C)$ with $A = 4.86886$, $B = 1113.928$, and $C = -10.409$ for $T = 239.6$–$371.5$ K [S1], gives $p_\mathrm{sat} = 34.6$ bar and $\mathrm{d}p_\mathrm{sat}/\mathrm{d}T = 79$ kPa/K at 345 K. A loop pressure drop of 100–150 kPa therefore corresponds to a temperature drop of 1.3–1.9 K. This is the basis of the 1–2 K used in Section 3.1 and Figure 4b.

## Note S2. Mass of the thermal transport subsystem, related to Sections 3.1 and 4.2

The thermal transport mass of 13.7 t in Table 1 is the sum of ~2 t for the pumped loops and 11.7 t for the LHPs.

**Pumped loops.** The estimate is for the two-phase loop of the hybrid architecture, whose flow is 8.5 kg/s (Note S1). We assume 20 loop modules of 0.5 MW each. The table below lists the items. The walls of the radiator flow tubes are part of the radiator areal density and are not counted here. The total is 1.3–2.7 t, depending mainly on the header material, and we adopt ~2 t. The vapor line is sized with vapor properties near 300 K, which is conservative at the 340–350 K loop temperature, where the vapor is denser.

| Item | Basis | Mass |
| --- | --- | --- |
| Ammonia in the radiator flow tubes | 6.6 m of tube per $m^2$ of panel, from the ISS panel geometry (22 tubes of 2.64 m on a 3.33 m × 2.64 m panel [S2]) × 9,112 $m^2$ = 60 km of tube; 3–4 mm inner diameter; mean two-phase density ~300 $kg/m^3$ | 0.13–0.23 t |
| Ammonia in the module headers | 20 modules of 0.5 MW; a 21 mm liquid line (~2 m/s) and a 72 mm vapor line, 30 m each | ~0.15 t |
| Header tube walls | 1.5 mm wall; steel (aluminum) | 2.1 t (0.7 t) |
| Manifolds | 20 g per $m^2$ of radiator | ~0.2 t |
| Pumps, with one redundant set | ~1 kg per kW of pumping power, with an allowance of 60 kW per set | ~0.1 t |
| Total | | ~2.7 t with steel headers, ~1.3 t with aluminum headers |

**LHPs.** We count 3,333 units of ~3 kW each (Section 3.1) at an assumed 3.5 kg per unit, or ~1.2 kg/kW, which gives 11.7 t. Published masses of ammonia LHPs bracket this assumption. A 4 m LHP radiator prototype with an aluminum envelope weighed 1.4 kg and carried 1.5 kW when horizontal, which is ~0.9 kg/kW [S3]. A small LHP for a 120 W load also weighed 1.4 kg [S4], which shows that the mass per kilowatt rises steeply for small units. A complete 1.5 kW deployable radiator with its LHP was reported at less than 10 kg/kW [S5], but most of that mass is the panel, which Table 1 counts under the radiators. Doubling the LHP mass would add 14 t, or 5–7% of the SSO totals.

## Note S3. Specific mass of the compute hardware, related to Section 4.2

Table 1 assumes 5 kg per kW of IT power for the compute hardware. Commercial systems are heavier at the rack level. An air-cooled NVIDIA DGX H100 system is 12.8 kg/kW (130 kg at 10.2 kW) [S6], and a liquid-cooled GB200 NVL72 rack is 11–12 kg/kW (~1.47 t with coolant at 120–132 kW) [S7].

Most of the rack mass is not compute hardware. The rack holds 18 compute trays of one rack unit each, 9 network switch trays, and 8 power shelves [S8, S9]. One manufacturer lists a gross weight of 28 kg for the compute tray [S10], and another lists a net weight of 32 kg for a liquid-cooled node with the same processors in the same 1U envelope [S11]. With ~120 kW per rack [S9], each tray draws at most ~6.7 kW, and an industry analysis estimates 6.3 kW [S12]. The trays are therefore 4–5 kg/kW. The 18 trays together weigh 0.50–0.58 t, which is 35–40% of the rack. The remaining 60–65% is the rack frame, power shelves, busbars, switches, cabling, and coolant manifolds. An orbital node needs its own power conversion and networking, but it does not need the rack frame or the AC power shelves, and its structure is counted separately in Table 1 (20% of the subsystem mass). The 5 kg/kW target thus corresponds to current liquid-cooled compute trays without the rack.

Two caveats apply. First, the tray masses are for terrestrial hardware. Space-qualified packaging, and the replacement of cold plates by LHP evaporators, could change them in either direction, and the radiation shielding is counted separately (Table S2). Second, other values have been assumed elsewhere. The Starcloud white paper places ~40 MW of 120 kW racks in a ~100 t launch, which implies ~2.5 kg/kW [S13]. We use 2.5 kg/kW and the 12.8 kg/kW of the DGX H100 as the bounds of the range in Section 4.4. If the hardware were as heavy as a complete GB200 rack (11.7 kg/kW), the SSO-A total would be 292 t instead of 212 t, and the annualized launch cost at $200/kg would rise from 44% to 61% of the terrestrial budget.

For the whole system, our totals are 21 kg/kW for SSO-A, 28 kg/kW for SSO-B, and 44 kg/kW for standard LEO (Figure 5). For comparison, a Starlink v2-mini satellite is ~20 kg/kW (575 kg for an estimated ~28 kW of array power) [S14], and an independent analysis of orbital data centers gives 34–59 kg/kW [S15].

## Table S1. Comparison of heat transport options from the chip to the radiator in microgravity, related to Section 3.1

| Option | Mechanism | Capacity and transport distance | Technology readiness and heritage | Key limitation |
| --- | --- | --- | --- | --- |
| Heat pipes | Passive capillary two-phase | Effective $k \approx 10^4$–$10^5$ W/(m·K); transport 1–2 m | TRL 9 (widespread spaceflight) | Short transport distance; wick dryout in microgravity |
| Loop heat pipes (LHPs) | Passive two-phase, closed loop | 0.1–1 kW in flight, ~3 kW demonstrated; 5–10 m transport | TRL 9 (flight heritage since the 1990s) [S16] | Microgravity start-up; operating limits depend on design |
| Single-phase MPFL | Pumped ammonia, sensible heat | 70 kW total, 35 kW per loop (ISS EATCS); ~211 kg/s at 10 MW | TRL 9 (ISS heritage) [S17] | High pumping power (~0.9% of the IT load); >10 t of fluid inventory at 10 MW (Note S1) |
| Two-phase MPFL | Pumped loop with boiling and condensation | Latent-heat transport; ~25× lower flow than single-phase at a 1–2 K temperature drop | Limited flight heritage; kW-class studies [S18] | Unresolved two-phase flow physics in microgravity [S19] |

TRL, technology readiness level; MPFL, mechanically pumped fluid loop; EATCS, External Active Thermal Control System of the ISS.

## Table S2. Radiation-shielding mass by architecture and its effect on the dawn–dusk SSO totals, related to Section 4.2

| Architecture | Shielding (t) | SSO-A total (t) | SSO-B total (t) | SSO-A launch-price ceiling ($/kg, 5-year life) |
| --- | --- | --- | --- | --- |
| No shielding (Table 1) | — | 212.0 | 283.9 | 452 |
| 1 platform × 10 MW | 4.9 | 217.9 | 289.8 | 439 |
| 81 nodes × 123 kW | 21.2 | 237.4 | 309.3 | 403 |
| 360 nodes × 28 kW | 34.9 | 253.8 | 325.7 | 377 |
| 1,000 nodes × 10 kW | 49.0 | 270.8 | 342.7 | 353 |

The shielding is 10 mm of aluminum-equivalent around the compute enclosure of each node (27 $kg/m^2$; enclosure volume of 1.3 × 1.6 $m^3$ per 125 kW of IT power). It is carried with the 20% structure allowance and added to the subsystems of Table 1. The launch-price ceiling is the price at which the annualized launch cost alone equals the terrestrial budget of $23.0M per year over a five-year life. These are upper-end estimates, because shielding concentrated on the memory and power stages would be lighter (Section 3.3).

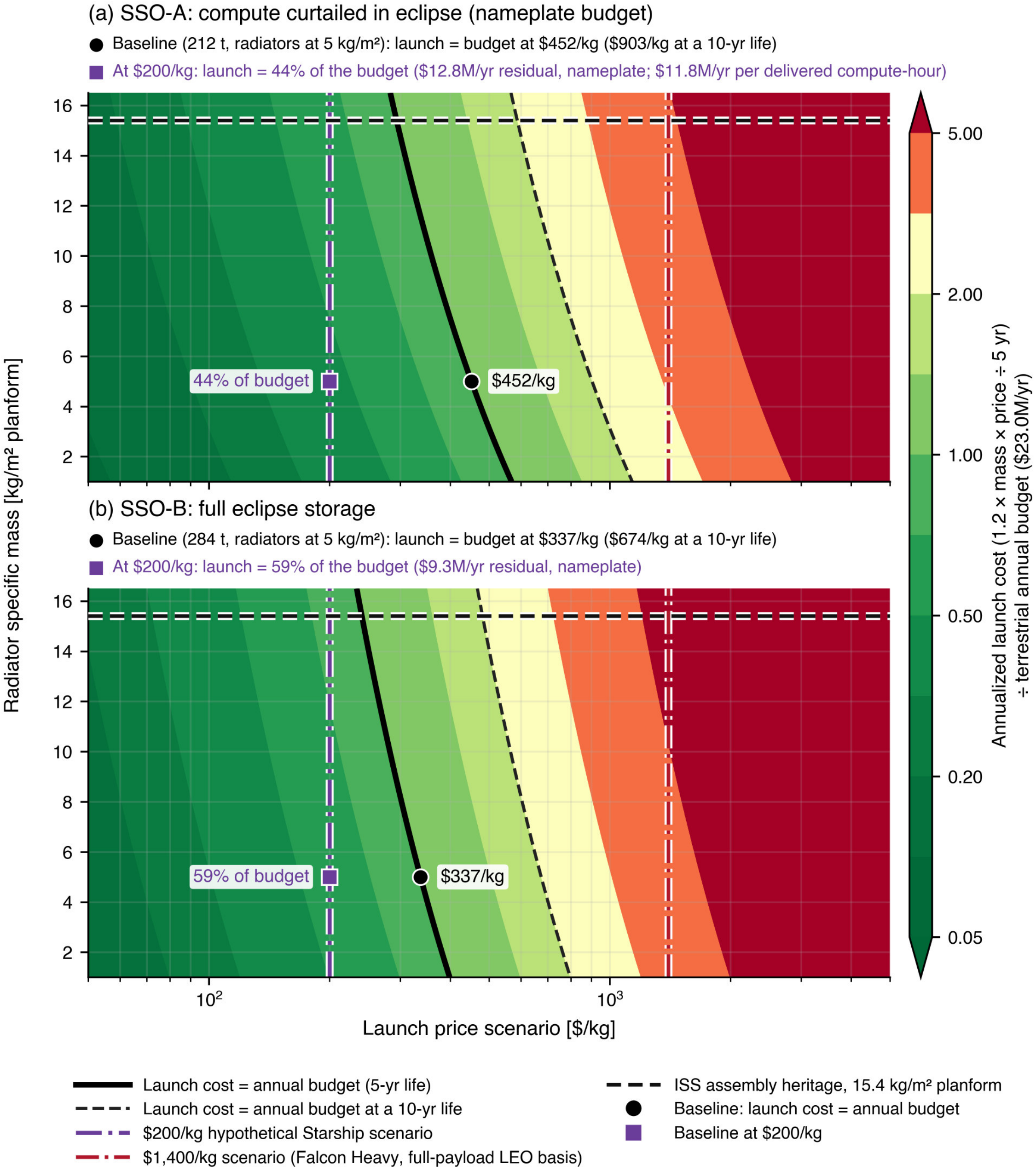

**Figure S1. Launch-budget map for dawn–dusk SSO, related to Section 4.4.** Annualized launch cost (1.2 × mass × price ÷ 5-year life) as a fraction of the terrestrial annual budget ($23.0M/yr), as a function of launch price and radiator specific mass, for (a) SSO-A (compute curtailed in eclipse) and (b) SSO-B (full eclipse storage). The solid black contour marks the price at which the annualized launch cost alone equals the annual budget. To its right, no non-launch cost is permissible. The dashed contour is the same boundary for a ten-year life. The vertical lines mark the $1,400/kg (red) and hypothetical $200/kg (purple) price scenarios (Table 2). The horizontal dashed line marks the ISS radiator assembly at 15.4 $kg/m^2$. The circle and the square mark the baseline design (radiators at 5 $kg/m^2$) at its launch-price ceiling and at $200/kg, and the notes above each panel give the values. Panel (a) is on the nameplate budget, and its note also gives the residual per delivered compute-hour.

Figure S1 maps the annualized launch cost over the two inputs with the widest ranges. The contours are nearly vertical. Across the whole 1–15.4 kg/m$^2$ range of radiator specific mass, the launch-price ceiling moves only from ~$570/kg to ~$295/kg for SSO-A and from ~$400/kg to ~$240/kg for SSO-B, while the launch price itself spans two orders of magnitude. Launch price is therefore the larger lever.

## Supplemental references